\documentclass[preprint,superscriptaddress,nofootinbib,preprintnumbers,amsmath,amssymb,11pt,aps,prd,longbibliography]{revtex4-1}
\usepackage[T1]{fontenc}
\usepackage[titles]{tocloft}
\cftsetindents{section}{0em}{2.5em}
\cftsetindents{subsection}{2.5em}{2.5em}
\usepackage[lofdepth,lotdepth,caption=false]{subfig}
\usepackage{amsfonts}
\usepackage{mathrsfs}
\usepackage{leftidx}
\usepackage{amssymb}
\usepackage{amsmath}
\usepackage{placeins}
\usepackage{relsize}
\usepackage{slashed}
\usepackage{multirow}
\usepackage[dvipsnames]{xcolor}
\usepackage{tikz}
\usepackage{array}
\usepackage{physics}
\usepackage{booktabs}
\usepackage{graphicx}
\usepackage{appendix}
\usepackage[caption=false]{subfig}
\usepackage{color}
\definecolor{SeaBlue}{rgb}{0.1,0.4,0.85}
\definecolor{DarkBlue}{rgb}{0.0,0.0,0.7}
\definecolor{NavyBlue}{rgb}{0.0,0.0,0.4}
\definecolor{Maroon}{rgb}{0.6,0.2,0.2}
\definecolor{SeaGreen}{rgb}{0.2,0.4,0.2}
\definecolor{Purple}{rgb}{0.7,0.1,0.6}
\definecolor{Red}{rgb}{0.8,0.2,0.2}
\definecolor{Black}{rgb}{0.0,0.0,0.0}
\definecolor{ZQS}{rgb}{0.01,0.227,0.451}
\definecolor{TS}{rgb}{0.588,0.31,0.05}
\usepackage[colorlinks,bookmarksnumbered, bookmarksopen, bookmarksopenlevel=3]{hyperref}
\hypersetup{colorlinks = true,linkcolor = NavyBlue,citecolor = red}
\usepackage{titlesec}
\titleformat{\section}{ \color{NavyBlue} \normalfont \scshape}{\thesection}{1em}{\bf \MakeUppercase}
\titleformat{\subsection}{ \color{NavyBlue}  \normalfont\scshape}{\thesubsection}{1em}{\bf }{}
\titleformat{\subsubsection}{ \color{NavyBlue}  \normalfont\itshape}{\thesubsubsection }{1em}{}{}

\usepackage{soul}
\usepackage{epsfig}
\usepackage{url}
\usepackage{float}
\newcommand{\be}{\begin{equation}}
\newcommand{\ee}{\end{equation}}
\newcommand{\bea}{\begin{eqnarray}}
\newcommand{\eea}{\end{eqnarray}}
\newcommand{\beq}{\begin{eqnarray}}
\newcommand{\eeq}{\end{eqnarray}}
\def\bit{\begin{itemize}}
\def\eit{\end{itemize}}
\def\ben{\begin{enumerate}}
\def\een{\end{enumerate}}

\newcommand{\Sec}[1]{Sec.~\ref{#1}}
\newcommand{\Secs}[2]{Secs.~\ref{#1} and \ref{#2}}

\DeclareSymbolFont{sumintfont}{U}{ntxexa}{m}{n}
\DeclareMathSymbol{\sumintop}{\mathop}{sumintfont}{"0E}
\newcommand{\sumint}{\sumintop\displaylimits}

\DeclareMathAlphabet\mathbfcal{OMS}{cmsy}{b}{n}

\begin{document}
\count\footins = 1000

\title{\color{NavyBlue} \Large Gauge dependence in bubble wall velocity calculation: a local thermal equilibrium study}

\author{Rongfeng Ou}
\affiliation{Department of Physics, College of Physics and Optoelectronic Engineering, Jinan University, Guangzhou 510632, P. R. China}

\author{Mengchao Zhang}
\email[Corresponding author, ]{mczhang@jnu.edu.cn}
\affiliation{Department of Physics, College of Physics and Optoelectronic Engineering, Jinan University, Guangzhou 510632, P. R. China}
\affiliation{Guangdong Provincial Key Laboratory of Micro-nano Optical Precision Fabrication Technologies and Applications, Jinan University, Guangzhou, 510632, Guangdong, China}

\begin{abstract}
\normalsize
We study the gauge dependence problem in the calculation of the bubble wall velocity $v_w$ during a cosmological first order phase transition (FOPT). To simplify the analysis, we work in the local thermal equilibrium (LTE) approximation, which is known to provide a reasonably accurate estimate of the bubble wall velocity $v_w$ in a broad range of scenarios. We explicitly demonstrate how the predicted bubble wall velocity $v_w$ depends on the gauge parameter $\xi$ within the conventional computational framework. We then identify the origin of this gauge dependence and discuss how a gauge-independent prediction for the bubble wall velocity $v_w$ can be obtained by performing a consistent perturbative expansion.
\end{abstract}

\maketitle
\tableofcontents
\clearpage

%%%%%%%%%%%%%%%%%%%%%%%%%%%%%%%%%%%%
\section{Introduction \label{sec:intro}}
%%%%%%%%%%%%%%%%%%%%%%%%%%%%%%%%%%%%

The direct detection of gravitational waves (GWs) and the evidence for a nanohertz stochastic GW background have opened new opportunities to explore the universe~\cite{LIGOScientific:2016aoc,NANOGrav:2023gor}.
Among the possible cosmological sources of stochastic GWs, first order phase transitions (FOPTs) are particularly interesting~\cite{Qiu:2026WallBraking,Han:2024NanoHertzSIDM}.
Such transitions can produce potentially observable GW signals~\cite{Witten:1984rs,Kamionkowski:1993fg,Apreda:2001us,Caprini:2019egz,Weir:2017wfa,Xiao:2023NanoHertz,Li:2026SecludedDarkGW} and may also be connected to baryogenesis and dark matter production~\cite{Morrissey:2012db,Huang:2018aja,Asadi:2021yml,Azatov:2021ifm,Jiang:2023FilteredDM}.
Understanding their dynamics is therefore important for connecting particle physics models with cosmological observables.

A cosmological FOPT can proceed through the nucleation of bubbles of the phase with lower free energy within a metastable background.
For a transition that completes, these bubbles grow and overlap, converting the universe to the new phase.
A quantitative description requires a precise prediction of the bubble wall velocity (labeled by $v_w$).
Its value affects the transition history, the partition of the released energy between the scalar field and bulk fluid motion, and the GW signal sourced by the plasma~\cite{Espinosa:2010hh,Hindmarsh:2013xza,Hindmarsh:2015qta,Caprini:2015zlo,Caprini:2019egz,Wang:2021BeyondBag}.
In electroweak baryogenesis, the wall velocity also affects the transport of particle asymmetries and hence the resulting baryon asymmetry~\cite{Morrissey:2012db,Dorsch:2021ubz,Tang:2026CxSMWall,Huang:2018aja}.
These connections motivate a controlled calculation of $v_w$.

Within a semiclassical transport description, the wall velocity can be determined by solving the scalar-field equation together with the plasma transport equations and the energy-momentum conservation equations~\cite{Moore:1995ua,Moore:1995si,Konstandin:2014zta,Laurent:2022jrs,Ekstedt:2024fyq,Wang:2020BeyondLeadingLog}.
For a concrete particle model, this calculation is generally very demanding.
Many phenomenological studies therefore treat $v_w$ as a free parameter or estimate it within a simplified framework~\cite{Han:2020WallBenchmarks,Chen:2023AsymmetricDarkGW}.
One such simplified framework is the local thermal equilibrium (LTE) approximation: the plasma distribution functions are taken to have their equilibrium forms at a local temperature and fluid velocity, and the wall--plasma system is described by a scalar field coupled to a relativistic fluid~\cite{Balaji:2020yrx,BarrosoMancha:2020fay,Ai:2021kak,Wang:2022txy,Ai:2023see,Si:2025pik}.
In the ideal, nondissipative treatment of the wall, entropy conservation provides an additional matching condition, allowing stationary LTE wall velocities to be determined without solving the Boltzmann equations explicitly.
The quantitative accuracy of this approximation is model and regime dependent, since out-of-equilibrium effects can modify the wall velocity~\cite{Laurent:2022jrs,Branchina:2026gqf,Jiang:2023InertWall}.
Nevertheless, LTE provides a useful setting in which to isolate the role of equilibrium thermodynamics in the wall-velocity calculation, and in many cases, it yields reliable estimates of $v_w$.

The issue addressed in this work is the gauge dependence of perturbative predictions for $v_w$.
In a gauge theory, the effective potential generally depends on the gauge-fixing parameter away from its extrema~\cite{Jackiw:1974cv,Fukuda:1975di,Nielsen:1975fs}.
This does not conflict with gauge independence of physical observables: the Nielsen identity relates a change of gauge to a change of field coordinates, and the value of the exact effective potential at an extremum is gauge independent.
At finite perturbative order, however, an inconsistent treatment of the potential, its extrema, or the nucleation calculation can spoil the required cancellations.
Gauge dependence and its consistent treatment have been extensively studied for FOPT quantities, including critical temperatures~\cite{Athron:2022GaugeUncertainties}, nucleation rates, and GW predictions~\cite{Patel:2011th,Andreassen:2014eha,Andreassen:2014gha,Metaxas:1995ab,Chiang:2017zbz,Gould:2021oba,Croon:2020cgk,Lofgren:2021ogg,Hirvonen:2021zej,Feng:2026Cogenesis}.
In particular, systematic gauge-independent frameworks for thermal bubble nucleation, up to next-leading-order (NLO), are available~\cite{Lofgren:2021ogg,Hirvonen:2021zej}.

Gauge-consistent FOPT calculations have also been combined with LTE wall-velocity estimates in recent GW studies~\cite{RamseyMusolf:2024LTE,Gould:2024LTE,Feng:2026Gauge}.
The model independent framework of Ref.~\cite{Ai:2023see} approximates the sound speed in each phase as temperature independent and characterizes the hydrodynamics by four thermodynamic parameters.
In the additional limit $c_{s,+}^2=c_{s,-}^2=1/3$, it provides a two-parameter closed-form fit for $v_w$, which is used, for example, in Ref.~\cite{RamseyMusolf:2024LTE}.
Calculations retaining the temperature dependence of the equation of state (EOS) have also been developed~\cite{Si:2025pik,Wang:2023ModelDependent}.
Our focus is the interplay between this full-EOS dependence and gauge artifacts in the $v_w$ prediction.

To study this interplay, we use a dark sector Abelian Higgs model and retain the temperature-dependent EOS in the LTE matching conditions and fluid equations.
We investigate how the gauge dependence of the nucleation temperature and of the two-phase thermodynamics propagates into the stationary wall velocity.
We also compare the full-EOS result with the two-parameter fit, using the same underlying thermodynamic calculation and the same reference temperature.
This comparison separates the effects of the hydrodynamic approximation from those of the perturbative treatment of the gauge theory.
The analysis complements recent developments in microscopic wall-velocity calculations, including the public package \texttt{WallGo}, and studies of their theoretical uncertainties~\cite{Ekstedt:2024fyq,vanDeVis:2025zvs}.
We further discuss how a consistent perturbative organization helps to obtain gauge-independent results to a certain order.

The rest of this paper is organized as follows.
In \Sec{sec:bw}, we review the LTE hydrodynamic equations, specify the nucleation criterion, and describe the full-EOS calculation and its comparison with the two-parameter fit.
In \Sec{sec:model}, we introduce the dark-sector Abelian Higgs model and its perturbative setup.
\Sec{sec:bw_dep} discusses the gauge dependence of the conventional calculation, and \Sec{sec:bw_indep} presents the gauge-independent strategy.
We conclude this work in \Sec{sec:conclu}.

%%%%%%%%%%%%%%%%%%%%%%%%%%%%%%%%%%%%
\section{Bubble wall velocity in the local thermal equilibrium approximation \label{sec:bw}}
%%%%%%%%%%%%%%%%%%%%%%%%%%%%%%%%%%%%

For completeness, we review the ideal LTE description of an expanding bubble~\cite{Espinosa:2010hh,Hindmarsh:2020hop,Ai:2021kak,Wang:2022txy,Ai:2023see,Si:2025pik}.
We use the metric signature $(-,+,+,+)$ and natural units.
The hydrodynamic treatment assumes a thin wall on macroscopic scales, neglects cosmic expansion during the local bubble evolution, and describes a wall that has reached an approximately constant velocity.
The gauge-fixing parameter $\xi$ is suppressed in the notation in this section unless needed explicitly.

%%%%%%%%%%%%%%%%%%%%%%%%%%%%%%%%%%%%
\subsection{Basic description of the scalar field--fluid system \label{sec:bw_basic}}
%%%%%%%%%%%%%%%%%%%%%%%%%%%%%%%%%%%%

The system consists of a scalar order parameter $\phi(x)$ coupled to a relativistic fluid, with energy and momentum exchanged between the two sectors.
In LTE and at vanishing chemical potentials, the local plasma state is specified by a temperature $T(x)$ and a bulk four velocity $u^\mu(x)$, with $u^\mu u_\mu=-1$.
For a homogeneous scalar background, the free energy density is given by the finite temperature effective potential~\cite{Song:2022EWPTPrecision},
\begin{equation}
V_{\rm eff}(\phi,T)=V_{\rm vac}(\phi)+V_T(\phi,T)\, .
\label{eq:02_01}
\end{equation}
Here $V_{\rm vac}$ denotes the full zero-temperature contribution at the chosen perturbative order, including vacuum loop corrections, whereas $V_T$ denotes the thermal contribution.
This notation distinguishes $V_{\rm vac}$ from the tree-level potential $V_0$ introduced in \Sec{sec:model}.
Field independent thermal terms, such as a contribution proportional to $T^4$, affect the pressure, enthalpy, and sound speed, and thus must be retained for all degrees of freedom (d.o.f.) included in the fluid.

We label the symmetric (false) phase by ``$+$'' and the broken (true) phase by ``$-$''.
In the temperature range where both phases exist, their order parameters satisfy
\begin{equation}
\left.\frac{\partial V_{\rm eff}(\phi,T)}{\partial\phi}\right|_{\phi=\phi_\pm(T)}=0\, ,
\label{eq:02_01a}
\end{equation}
with positive curvature at a local minimum.
The phase free energy densities are
\begin{equation}
\mathcal F_\pm(T)\equiv V_{\rm eff}(\phi_\pm(T),T)\, .
\label{eq:02_01b}
\end{equation}
The corresponding thermodynamic quantities are
\begin{align}
p_\pm&=-\mathcal F_\pm\, ,&
e_\pm&=\mathcal F_\pm-T\mathcal F_\pm'\, ,&
w_\pm&=e_\pm+p_\pm=-T\mathcal F_\pm'\, ,\nonumber\\
s_\pm&=\frac{w_\pm}{T}=-\mathcal F_\pm'\, ,&
c_{s,\pm}^2&=\frac{dp_\pm/dT}{de_\pm/dT}
=\frac{\mathcal F_\pm'}{T\mathcal F_\pm''}\, ,&&
\label{eq:thermo_quant}
\end{align}
where primes denote total derivatives along a phase branch.
In particular, both the explicit temperature dependence of the effective potential and the implicit dependence through
$\phi_\pm(T)$ must be included:
\begin{equation}
\begin{aligned}
\mathcal{F}_\pm'(T) &= \frac{d}{dT} V_{\rm eff}\bigl(\phi_\pm(T),T\bigr) \\
&= \left.
\frac{\partial V_{\rm eff}(\phi,T)}{\partial T}
\right|_{\phi=\phi_\pm(T)} +
\left.
\frac{\partial V_{\rm eff}(\phi,T)}{\partial \phi}
\right|_{\phi=\phi_\pm(T)}
\frac{d\phi_\pm(T)}{dT}\, .
\end{aligned}
\label{eq:phase_first_derivative}
\end{equation}
The second term vanishes at the phase minimum by the stationarity condition.
And the second total derivative is given by
\begin{equation}
\mathcal F_\pm''(T) =
\left[ \frac{\partial^2 V_{\rm eff}(\phi,T)}{\partial T^2} -
\frac{\left(\dfrac{\partial^2 V_{\rm eff}(\phi,T)}{\partial T\,\partial\phi}\right)^2}
{\dfrac{\partial^2 V_{\rm eff}(\phi,T)}{\partial\phi^2}}\right]_{\phi=\phi_\pm(T)}\, .
\label{eq:phase_second_derivative}
\end{equation}
The second term accounts for the shift of the phase minimum with temperature. 

For an inhomogeneous wall, we use the local thermodynamic
approximation: the pressure and enthalpy at each point are
evaluated from the homogeneous background effective potential
at the local values of $\phi$ and $T$
\[
p(\phi,T)=-V_{\rm eff}(\phi,T)\, ,
\qquad
w(\phi,T) =T\left(\frac{\partial p(\phi,T)}{\partial T}\right)_{\phi}\, .
\]
At the phase minima, these expressions reduce to the thermodynamic relations given above.
The energy-momentum tensor can be decomposed as
\begin{equation}
T^{\mu\nu}=T^{\mu\nu}_\phi+T^{\mu\nu}_f,
\label{eq:02_03}
\end{equation}
with
\begin{align}
T^{\mu\nu}_\phi&=\partial^\mu\phi\,\partial^\nu\phi
-g^{\mu\nu}\left[\frac12(\partial\phi)^2+V_{\rm vac}(\phi)\right],
\label{eq:02_04}\\
T^{\mu\nu}_f&=wu^\mu u^\nu+g^{\mu\nu}\left[p+V_{\rm vac}(\phi)\right].
\label{eq:02_05}
\end{align}
Since $p$ already includes $-V_{\rm vac}$, the $+V_{\rm vac}$ term removes the vacuum contribution from the fluid sector and avoids double counting~\cite{Ai:2021kak,Hindmarsh:2020hop}.
The local equations are total energy-momentum conservation,
\begin{equation}
\partial_\mu T^{\mu\nu}=0,
\label{eq:02_06}
\end{equation}
and the scalar-field equation,
\begin{equation}
-\partial^2\phi+\frac{\partial V_{\rm eff}(\phi,T)}{\partial\phi}=0.
\label{eq:02_07}
\end{equation}
These expressions assume a canonical scalar kinetic term and neglect dissipative departures from LTE.
%Higher-order derivative terms must be included if required by the perturbative accuracy claimed for the effective-action calculation~\cite{Hirvonen:2021zej}.

%%%%%%%%%%%%%%%%%%%%%%%%%%%%%%%%%%%%
\subsection{Matching conditions at interfaces \label{sec:bw_matching}}
%%%%%%%%%%%%%%%%%%%%%%%%%%%%%%%%%%%%

The bubble wall separates the broken phase from the symmetric phase.
A shock front can additionally occur ahead of the wall, in which case both sides of the shock front are in the symmetric phase.
In the thin wall, late time limit, each interface can be treated as locally planar and stationary in its own rest frame.
Choosing the outward normal along $z$-direction, the fields depend only on $z$ in this local description.

In the wall rest frame, we use barred quantities for the fluid profiles and write
\begin{equation}
\bar u^\mu(z) =\bar\gamma(z)\bigl(1,0,0,-\bar v(z)\bigr)\, ,
\qquad
\bar\gamma(z) = \frac{1}{\sqrt{1-\bar v(z)^2}}\, .
\label{eq:02_08}
\end{equation}
Here $\bar v(z)>0$ is the magnitude of the fluid velocity in the wall rest frame, while its signed $z$ component is $-\bar v(z)$.
We similarly denote the temperature, pressure, and enthalpy profiles by $\bar T(z)$, $\bar p(z)$, and $\bar w(z)$, with
\[
\bar p(z)= p\bigl(\phi(z),\bar T(z)\bigr)\, ,
\qquad
\bar w(z)=w\bigl(\phi(z),\bar T(z)\bigr)\, .
\]

For a stationary planar wall, energy-momentum conservation $\partial_\mu T^{\mu 0}=0$ and $\partial_\mu T^{\mu 3}=0$ gives
\begin{equation}
\partial_z
\bigl(-\bar w\,\bar\gamma^2\bar v\bigr)=0\, ,
\qquad
\partial_z \left[ \frac{1}{2}(\partial_z\phi)^2 +\bar w\,\bar\gamma^2\bar v^2 +\bar p \right] =0\, ,
\label{eq:02_09}
\end{equation}
where the dependence on $z$ is implicit.
The scalar gradient vanishes in the phases on either side of the thin wall.
Consequently,
\begin{align}
\bar w_+\bar\gamma_+^2\bar v_+&=\bar w_-\bar\gamma_-^2\bar v_-\, ,
\label{eq:02_11}\\
\bar w_+\bar\gamma_+^2\bar v_+^2+\bar p_+
&=\bar w_-\bar\gamma_-^2\bar v_-^2+\bar p_-\, .
\label{eq:02_12}
\end{align}
Labeled quantities ``$\bar{\ast}_{\pm}$'' are evaluated just on the two sides of the wall, with velocities measured in the wall frame; for example, $\bar p_+=p_+(\bar T_+)$ and $\bar p_-=p_-(\bar T_-)$.
The local temperature, pressure, rest-frame energy density, enthalpy, and entropy are thermodynamic scalars: a bar on these quantities does not denote a Lorentz transformation of their values.
These two conditions can equivalently be written as
\begin{equation}
\bar v_+\bar v_-=\frac{\bar p_+-\bar p_-}{\bar e_+-\bar e_-}\, ,
\qquad
\frac{\bar v_+}{\bar v_-}=\frac{\bar e_-+\bar p_+}{\bar e_++\bar p_-}\, .
\label{eq:02_13}
\end{equation}

The same energy-momentum jump conditions also apply at a shock front:
\begin{equation}
\tilde v_+\tilde v_-=\frac{\tilde p_+-\tilde p_-}{\tilde e_+-\tilde e_-}\, ,
\qquad
\frac{\tilde v_+}{\tilde v_-}=\frac{\tilde e_-+\tilde p_+}{\tilde e_++\tilde p_-}\, .
\label{eq:02_14}
\end{equation}
Tildes refer to the shock, with velocities measured in its rest frame, while $+/-$ now denotes the upstream/downstream side of that interface.
For example, $\tilde p_\pm=p_+(\tilde T_\pm)$: the subscripts on the tilded quantities label locations, not different thermodynamic phases.

For the smooth, nondissipative LTE wall, Eqs.~\eqref{eq:02_06} and \eqref{eq:02_07}, together with the thermodynamic identities, imply entropy-current conservation~\cite{Ai:2021kak,Ai:2023see}:
\begin{equation}
\partial_\mu(su^\mu)=0
\quad\Longrightarrow\quad
\bar s_+\bar\gamma_+\bar v_+=\bar s_-\bar\gamma_-\bar v_-\, .
\label{eq:02_15}
\end{equation}
For a nonzero flux, using $w=Ts$ and Eq.~\eqref{eq:02_11}, we obtain
\begin{equation}
\bar T_+\bar\gamma_+=\bar T_-\bar\gamma_-\, .
\label{eq:02_15a}
\end{equation}
This third wall condition is not imposed across a shock.
A physical compression shock produces entropy, so its entropy flux satisfies $\tilde s_-\tilde\gamma_-\tilde v_-\geq\tilde s_+\tilde\gamma_+\tilde v_+$.
Equilibrium states on either side of a shock do not make the irreversible transition through the shock nondissipative.

%%%%%%%%%%%%%%%%%%%%%%%%%%%%%%%%%%%%
\subsection{Fluid differential equations in self-similar variables \label{sec:bw_fde}}
%%%%%%%%%%%%%%%%%%%%%%%%%%%%%%%%%%%%

Away from the interfaces, the fluid differential equations connect the wall and shock states to the fluid at the bubble centre and in the unperturbed exterior.
Once the initial bubble radius and wall-acceleration scale are negligible, a constant-velocity spherical expansion in a static cosmological background admits a self-similar description,
\begin{equation}
\zeta\equiv\frac{r}{t},
\label{eq:02_16}
\end{equation}
where $r$ is the distance from the bubble center and $t$ is the time elapsed since nucleation.
We reserve label $\xi$ for the gauge-fixing parameter.
The velocity $v(\zeta)$ is measured in the bubble center frame, which coincides with the rest frame of the distant unperturbed plasma.
For the expanding bubble profiles considered here, $v(\zeta)\geq0$ denotes outward flow; it is not the positive wall-frame speed used in Eq.~\eqref{eq:02_08}.

In the smooth bulk regions, energy-momentum conservation implies~\cite{Espinosa:2010hh,Hindmarsh:2020hop,Ai:2023see} 
\begin{equation}
\gamma^2(1-v\zeta)\left[\frac{\eta^2}{c_s^2}-1\right]
\frac{dv}{d\zeta}=\frac{2v}{\zeta}\, ,
\label{eq:02_17}
\end{equation}
where
\begin{equation}
\eta(\zeta,v)\equiv\frac{\zeta-v}{1-\zeta v}\, .
\label{eq:02_18}
\end{equation}
This is the speed of the reference shell $r=\zeta t$ relative to the local fluid.
The signed fluid velocity in that shell's rest frame, as definition in Eq.~(\ref{eq:02_08}), is $-\eta$.
In particular, there is
\begin{equation}
\bar v_\pm=\eta\bigl(v_w,v(v_w^\pm)\bigr)\, ,
\label{eq:wall_boost}
\end{equation}
with $v(v_w^\pm)$ the fluid velocities immediately on either side of the wall in the bubble center frame. 
Besides, the temperature differential equation is
\begin{equation}
\frac{d\ln T}{d\zeta}=\gamma^2\eta\frac{dv}{d\zeta}\, .
\label{eq:02_19}
\end{equation}

These two differential equations are solved together, using $c_s^2=c_{s,+}^2(T)$ outside the wall and $c_s^2=c_{s,-}^2(T)$ inside it.
We do not replace these functions by constants in the full-EOS calculation.
The equations hold in smooth regions; discontinuities are treated with the matching conditions of \Sec{sec:bw_matching}.

%%%%%%%%%%%%%%%%%%%%%%%%%%%%%%%%%%%%
\subsection{Different hydrodynamic solutions \label{sec:bw_classes}}
%%%%%%%%%%%%%%%%%%%%%%%%%%%%%%%%%%%%

We consider an isolated bubble with an unperturbed exterior.
The boundary conditions are
\begin{equation}
v(0)=0\, ,\quad v(\zeta_{\rm far})=0\, ,\quad
T(\zeta_{\rm far})=T_N\, ,
\label{eq:far_boundary}
\end{equation}
where $\zeta_{\rm far}$ lies beyond the outermost disturbance; it can be chosen as $\zeta_{\rm far}=1$ for causal profiles with subluminal walls and shocks.
The identification of the exterior temperature with $T_N$ assumes that cosmic cooling and reheating by other bubbles are negligible over the local evolution being described.
It does not require the temperatures immediately beside the wall to equal $T_N$.
The calculation of $T_N$ is discussed in \Sec{sec:bw_nuc}.

\begin{figure}[!htbp]
\centering
\includegraphics[width=0.90\textwidth]{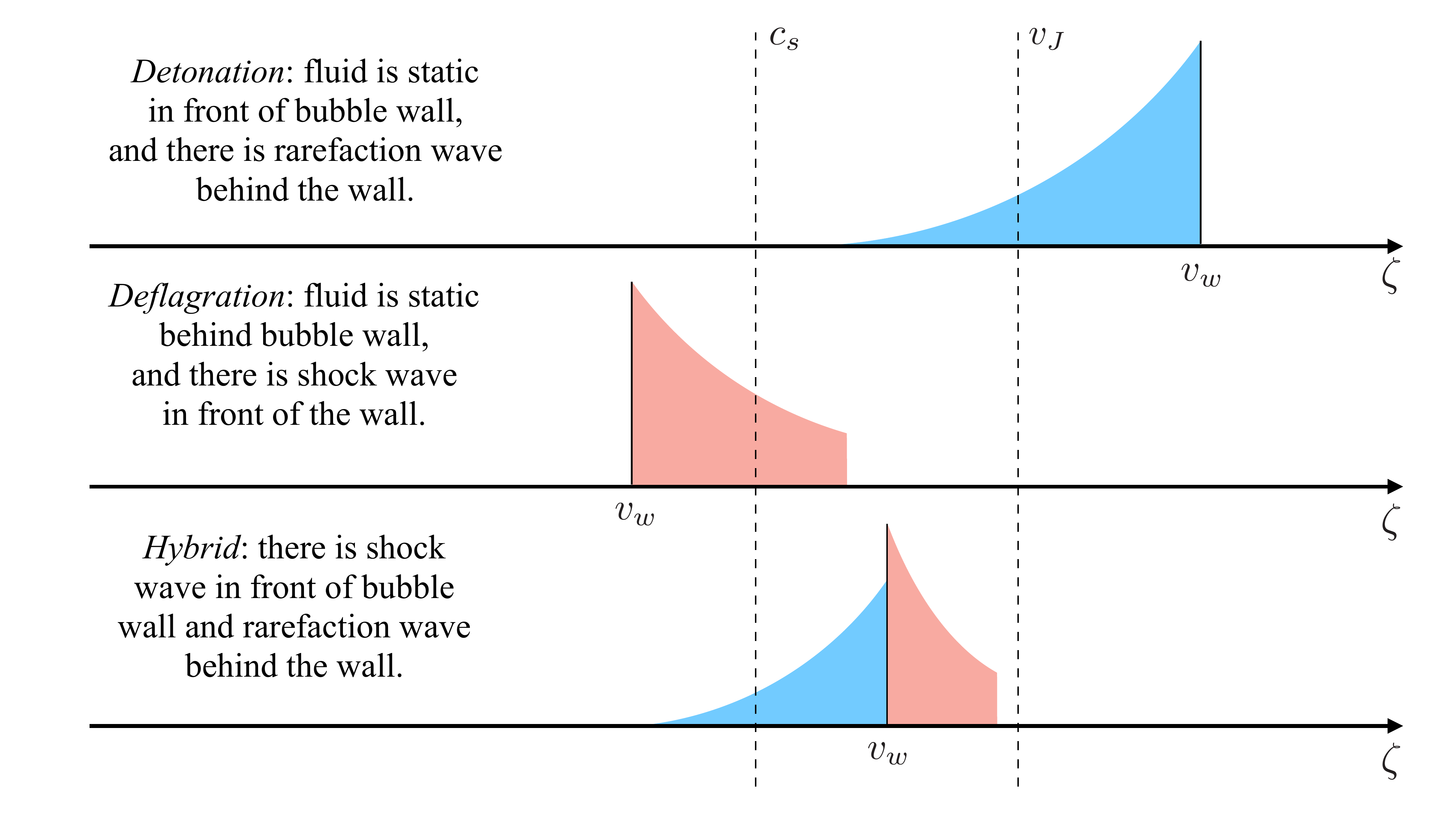}
\caption{Schematic fluid-velocity profiles for the standard hydrodynamic branches. Shaded regions represent smooth flowing fluid, while jumps are treated with interface matching conditions. The dashed $c_s$ and $v_J$ markers indicate representative branch thresholds only; the curves illustrate the topology of the profiles rather than quantitative sonic locations. In the full-EOS calculation the phase dependent sound speeds vary with local temperature, and the Jouguet threshold is determined for each upstream state.}
\label{fig:2_01}
\end{figure}

The usual expanding bubble solutions fall into detonation, deflagration, and hybrid branches~\cite{Espinosa:2010hh,Hindmarsh:2020hop,Feng:2024HiddenHydro}.
For illustration, in Fig.~\ref{fig:2_01} we present a schematic presentation of these three branches. 
Following we give a brief description. 

\paragraph*{Detonation.}
For the usual weak-detonation branch, the fluid incident on the wall is supersonic in the wall frame, so acoustic signals from the wall do not propagate into the exterior ahead of it.
The exterior consequently remains at rest and at temperature $T_N$:
\begin{equation}
v(\zeta)=0\, , \quad T(\zeta)=T_N\, ,\qquad {\rm for }\ \  \zeta>v_w\, .
\label{eq:02_20}
\end{equation}
Thus
\begin{equation}
\bar v_+=v_w\, ,\qquad \bar T_+=T_N\, .
\label{eq:02_20_wall}
\end{equation}

For a weak detonation, even the sound emitted towards the wall from the fluid immediately behind it cannot catch up with the wall. 
The \emph{Jouguet limit} correspond to the case where this sound just keeps pace with the wall. 
More explicitly, the downstream fluid has signed velocity $-\bar v_-$ in the wall rest frame.
And thus this sound signal's forward propagating velocity in the wall rest frame is given by
\begin{equation}
-\bar v_{\rm sound} = \frac{c_{s,-}(\bar T_-)-\bar v_-}{1-c_{s,-}(\bar T_-)\bar v_-}\, .
\label{eq:detonation_sound_velocity}
\end{equation}
For $\bar v_->c_{s,-}(\bar T_-)$, $-\bar v_{\rm sound}$ is negative, which means the signal is carried away from the wall by the downstream flow. 
At $\bar v_-=c_{s,-}(\bar T_-)$, it vanishes.
This equality is the Jouguet condition for a detonation.
Appendix~\ref{app:full_eos_jouguet} shows how the wall matching conditions determine both the downstream temperature at the Jouguet point and the corresponding wall speed $v_J$ for the full-EOS.
For a full EOS, $v_J$ must be obtained from those conditions, not imported from the simple bag-model formula.
And the bubble wall velocity in the weak detonation branch must satisfy
\[
v_w > v_J\, .
\]

The outgoing flow behind the wall relaxes through a rarefaction wave to a static central region.
If needed, profile of the rarefaction wave can be determined by matching conditions and fluid differential equations. 

\paragraph*{Deflagration.}
On the standard weak deflagration branch, the fluid behind the subsonic wall is at rest, and the boundary conditions are
\begin{equation}
v(\zeta)=0\quad {\rm for}\ \  0\leq\zeta<v_w\, ,\quad  \bar v_-=v_w<c_{s,-}(\bar T_-)\, .
\label{eq:deflagration_boundary}
\end{equation}
The first condition is a simple corollary of Eq.~(\ref{eq:02_17}).
The second condition can be understood via Eq.~(\ref{eq:detonation_sound_velocity}), which says that the sound signal emitted towards the wall from the downstream fluid can catch up with the wall.

In this case, nontrivial fluid profile in front of the bubble, which is the shock wave, is needed to relate the bubble wall to the stationary fluid at $\zeta_{\rm far}$.
The moving wall compresses and heats the symmetric phase fluid in front of it. 
Thus for an ordinary compression shock wave, there are $\bar T_+>T_N$ and $\bar v_+ < v_w$. 
Fluid velocity and temperature in the shock wave can be determined by Eqs.~\eqref{eq:02_17} and \eqref{eq:02_19}.

\emph{Hybrid, or supersonic deflagration.}
In the conventional three-branch picture, hybrids occupy the intermediate velocity range $c_{s,-}(\bar T_-)<v_w<v_J$.
They combine a leading shock wave with a trailing rarefaction wave, with fluid motion on both sides of the wall.

The downstream condition differs from that of an ordinary weak deflagration. 
A rarefaction profile connecting a stationary center to outward-moving fluid near the wall requires $\bar v_-\geq c_{s,-}(\bar T_-)$.
On the deflagration branch, however, the strict inequality would correspond to a strong deflagration, which is excluded from the standard solution family because of its instability. 
The compatible condition is therefore
\begin{equation}
\bar v_-=c_{s,-}(\bar T_-)\, . 
\label{eq:hybrid_boundary}
\end{equation}
This is the \emph{Jouguet-deflagration condition}.
As before, the profiles of leading shock wave and trailing rarefaction wave can be determined by fluid differential Eqs.~(\ref{eq:02_17}) and~(\ref{eq:02_19}). 

%%%%%%%%%%%%%%%%%%%%%%%%%%%%%%%%%%%%
\subsection{Nucleation temperature \label{sec:bw_nuc}}
%%%%%%%%%%%%%%%%%%%%%%%%%%%%%%%%%%%%

The nucleation temperature sets the unperturbed exterior state for the local bubble wall velocity problem considered here.
We distinguish this background temperature from the wall temperatures $\bar T_\pm$.

When bubble nucleation is dominated by thermal fluctuations, the relevant critical bubble is typically $O(3)$-symmetric in three-dimensional space. 
The corresponding nucleation rate per unit volume is~\cite{Coleman:1977py,Callan:1977pt,Linde:1980tt,Athron:2023Review,Guo:2023NucleationUncertainty}
\begin{equation}
\Gamma(T)=A(T)e^{-S_3(T)/T}\, ,\qquad {\rm with}\ \ 
A(T)\simeq T^4\left[\frac{S_3(T)}{2\pi T}\right]^{3/2}\, .
\label{eq:Gamma_nucl_new}
\end{equation}
And the 3-dimensional action is given by
\begin{equation}
S_3(T)=4\pi\int_0^\infty dr\,r^2\left[
\frac12\left(\frac{d\phi_b}{dr}\right)^2
+V_{\rm eff}(\phi_b,T)-V_{\rm eff}(\phi_+(T),T)\right],
\label{eq:S3_def_new}
\end{equation}
where
\begin{equation}
\frac{d^2\phi_b}{dr^2}+\frac2r\frac{d\phi_b}{dr}
=\left.\frac{\partial V_{\rm eff}}{\partial\phi}\right|_{\phi=\phi_b},
\qquad {\rm with}\ \  \phi_b'(0)=0\quad {\rm and}\ \  \phi_b(\infty)=\phi_+(T).
\label{eq:bounce_eom_new}
\end{equation}
Equations~\eqref{eq:S3_def_new} and \eqref{eq:bounce_eom_new} state the conventional local approximation~\cite{Zeng:2026ThermalTools}.
A calculation at higher perturbative accuracy must also include any effective-action derivative terms and prefactor contributions required by its power counting~\cite{Lofgren:2021ogg,Hirvonen:2021zej}.

Rather than impose a fixed value such as $S_3(T_N)/T_N=140$, we use the more precise cumulative one-bubble criterion to determine $T_N$~\cite{Athron:2022Supercool,Athron:2023Review,Wang:2020Supercooled}:
\begin{equation}
\mathcal N(T_N)\equiv\int_{t_c}^{t_N}dt\,
\frac{\Gamma[T(t)]}{H(t)^3}=\int_{T_N}^{T_c}\frac{dT}{T}\,
\frac{\Gamma(T)}{H(T)^4}=1\, .
\label{eq:nucleation_integral}
\end{equation}
Here $T(t_c)=T_c$, with $T_c$ the critical temperature that satisfy $\mathcal F_+(T_c)=\mathcal F_-(T_c)$~\cite{Wang:2019LeptonSpecific}.
$H$ is the cosmological expansion rate.
In this work we assume the nucleation happens at a radiation dominant period, and thus $H$ is given by
\[ H(T) = \sqrt{8\pi G\rho_{\rm tot}/3} = 1.66 \frac{T^2}{M_{\rm Pl}} \sqrt{g_\ast}\, , \]
with $g_\ast$ the effective degree of freedom. 

%%%%%%%%%%%%%%%%%%%%%%%%%%%%%%%%%%%%
\subsection{Wall-velocity determination: full-EOS method and two-parameter fit \label{sec:bw_framework}}
%%%%%%%%%%%%%%%%%%%%%%%%%%%%%%%%%%%%

The calculation follows the sequence
\begin{equation}
\mathcal{L} \Longrightarrow V_{\rm eff}(\phi,T)\Longrightarrow
\bigl\{T_N,\,\mathcal{F}_+(T),\,\mathcal{F}_-(T)\bigr\}
\Longrightarrow 
\bigl\{\bar T_+\bar\gamma_+ ,\, \bar T_-\bar\gamma_-\bigr\}
\Longrightarrow 
v_w.
\label{eq:logic_chain_new}
\end{equation}
We determine stationary velocities with the full temperature-dependent EOS.
%We also test their stability against a small change in wall speed in a specified quasistatic approximation.
For comparison, we use the two-parameter LTE fit of Ref.~\cite{Ai:2023see}.
Both velocity calculations use the same model point, perturbative prescription, and nucleation temperature.

\bigskip

\paragraph*{Wall-state curves and the entropy condition.}
We first determine $T_N$ and the phase free energies as described in \Secs{sec:bw_nuc}{sec:bw_basic}.
All thermodynamic quantities and their derivatives are obtained consistently from these free energies.
We retain the temperature dependence of the EOS throughout the fluid profile.
In particular, we do not replace the sound speeds by constants.

For each trial $v_w$, we impose energy and momentum matching at the wall (Eqs.~\eqref{eq:02_11} \eqref{eq:02_12}).
We also impose matching conditions for each branch (Eqs.~\eqref{eq:02_20_wall}~\eqref{eq:deflagration_boundary}~\eqref{eq:hybrid_boundary}) and the exterior boundary conditions  (Eqs.~\eqref{eq:far_boundary}).
We leave the entropy condition Eqs.~\eqref{eq:02_15a} for the final root search.
Thus we can obtain the wall-state curves with $v_w$ been the variable
\begin{equation}
\bar T_\pm(v_w)\, ,\quad \bar v_\pm(v_w)\, ,
\quad
\mathcal R(v_w)\equiv
\frac{\bar T_+\bar\gamma_+-\bar T_-\bar\gamma_-}{T_N}\, .
\label{eq:LTE_residual}
\end{equation}
Here we define the residual ratio $\mathcal R$ which measures the violation of entropy-flux conservation.
It is clear that the root of $\mathcal R(v_w)=0$ gives the candidate bubble wall velocity. 
There might be more than one root of $\mathcal R(v_w)=0$, and thus we call these roots candidates and label them by $v_*$. 
In the following we will explain how to pick the correct bubble wall velocity from those $v_*$. 
%The detail about the construction of wall-state curves $\bar T_\pm(v_w)$ and $v_\pm(v_w)$ can be found in the Appendix. 
%Appendix~\ref{app:wall_state_curves} gives the construction of $\bar T_\pm(v_w)$ and $\bar v_\pm(v_w)$ on each hydrodynamic branch and illustrates the resulting entropy residual $\mathcal R(v_w)$ for the two benchmark points.

\bigskip

\paragraph*{Stability test.}
For a candidate $v_*$ to be a physical bubble wall velocity, this root should be stable. 
We label the net pressure acting on the wall by $\mathcal P_{\rm net}(v_w)$, and thus stability requires $\mathcal P_{\rm net}'(v_w) < 0$. 
This is because if $P_{\rm net}'(v_*)<0$, a slightly faster wall slows down and a slightly slower wall speeds up.
Inversely, if $P_{\rm net}'(v_*)>0$, the pressure drives the speed further from $v_*$, and the root is unstable.

But it should be noticed that the net pressure constructed from the already obtained wall-state curves $ T_\pm(v_w)$ and $\bar v_\pm(v_w)$ are meaningless, because condition~\eqref{eq:02_12} has forced the corresponding net pressure to be zero, i.e.
\begin{equation}
 (\bar w_-\bar\gamma_-^2\bar v_-^2+\bar p_-) - (\bar w_+\bar\gamma_+^2\bar v_+^2 + \bar p_+) = 0
\end{equation}

So for the stability test, we cannot impose Eqs.~\eqref{eq:02_11} and \eqref{eq:02_12} in the beginning. 
Instead, we should impose Eqs.~\eqref{eq:02_11} and \eqref{eq:02_15a}, then vary $v_w$ near $v_*$ and evaluate the imbalance in Eq.~\eqref{eq:02_12}.
Keeping Eqs.~\eqref{eq:02_11} and \eqref{eq:02_15a} satisfied does not fix the temperatures or fluid velocities.
We solve for them again at a $v_w$ which is near $v_*$.
We denote the new wall states by $\bar T_\pm^{\rm qs}(v_w)$ and $\bar v_\pm^{\rm qs}(v_w)$, 
with "$^{\rm qs}$" means quasistatic: we assume the fluid is always in local equilibrium state after a small change of $v_w$. 
Then the net pressure that can be used to test stability will be
\begin{equation}
\begin{aligned}
P_{\rm net}(v_w)={}&
p_-(\bar T_-^{\rm qs})
+w_-(\bar T_-^{\rm qs})(\bar\gamma_-^{\rm qs})^2(\bar v_-^{\rm qs})^2\\
&-p_+(\bar T_+^{\rm qs})
-w_+(\bar T_+^{\rm qs})(\bar\gamma_+^{\rm qs})^2(\bar v_+^{\rm qs})^2\, .
\end{aligned}
\label{eq:qs_net_pressure}
\end{equation}
At the root, $P_{\rm net}(v_*)=0$.
In actual numerical calculations, $P_{\rm net}'(v_*)$ can be approximately obtained by
\begin{equation}
P_{\rm net}'(v_*)\simeq
\frac{P_{\rm net}(v_*+\Delta v)-P_{\rm net}(v_*-\Delta v)}
{2\Delta v}.
\label{eq:qs_pressure_derivative}
\end{equation}
with $\Delta v \ll 1$. 

This test concerns uniform changes in wall speed under the stated assumptions.
It does not test wall-shape perturbations or delayed fluid and shock responses~\cite{Megevand:2013stability}.
Local stability also does not ensure that a bubble evolving from nucleation reaches this state~\cite{Krajewski:2024lbo}.

Among the candidate velocities $v_*$ that pass the quasistatic stability test, we take the smallest as our LTE estimate of the stationary wall velocity $v_w$. 
If we find no such root on the hydrodynamic branches considered, we leave $v_w$ undetermined and show a gap in the corresponding full-EOS curve.

\bigskip

\paragraph*{Two-parameter LTE fit.}
For comparison, we use the closed-form fit of Ref.~\cite{Ai:2023see}.
It assumes $c_{s,+}^2=c_{s,-}^2=1/3$ and uses two parameters 
\begin{align}
\alpha_N &\equiv
\frac{[e_+(T_N)-3p_+(T_N)]-[e_-(T_N)-3p_-(T_N)]}
{3w_+(T_N)}\, ,\label{eq:alpha_fit_definition}\\
\Psi_N &\equiv\frac{w_-(T_N)}{w_+(T_N)}\, .
\label{eq:psi_fit_definition}
\end{align}
All the thermal quantities are evaluated at the same temperature $T_N$.
Then one can define three velocities
\begin{align}
v_{\rm low}&=\left[\frac{3\alpha_N+\Psi_N-1}{2(2-3\Psi_N+\Psi_N^3)}\right]^{1/2}\, ,
\label{eq:fit_low}\\
v_{\rm high}&=v_J^\ast
\left[1-0.2233\frac{(1-\Psi_N)^{1.704}}{\alpha_N}\right]\, ,
\label{eq:fit_high}\\
v^\ast_J&=\frac{1+\sqrt{3\alpha_N^2+2\alpha_N}}
{\sqrt3(1+\alpha_N)}\, .
\label{eq:fit_jouguet}
\end{align}
The interpolating fit is
\begin{equation}
v_w^{\rm fit}=\left(|v_{\rm low}|^q+|v_{\rm high}|^q\right)^{1/q}\, ,
\quad q=-3.433\, .
\label{eq:vw_two_parameter_fit}
\end{equation}
Here $v^\ast_J$ is the Jouguet threshold of this simplified approximation, not the Jouguet velocity under a full EOS. 
The fit applies in deflagration/hybrid branch with $0<\Psi_N<1$, $\alpha_N>(1-\Psi_N)/3$, and $v_w^{\rm fit}<v_J^\ast$.
For detonations, the two-parameter fit above does not apply.
But $v_w$ in detonation case under above approximation can be analytically calculated, see Ref.~\cite{Ai:2023see} for details. 

%%%%%%%%%%%%%%%%%%%%%%%%%%%%%%%%%%%%
\section{Dark-sector Abelian Higgs model and conventional method \label{sec:model}}
%%%%%%%%%%%%%%%%%%%%%%%%%%%%%%%%%%%%

We use the Abelian Higgs model to compare conventional and gauge-independent predictions for $v_w$.
This section fixes the model, gauge convention, and conventional calculation method.
We retain the one-loop result with ring resummation as a reference.
We also specify its two-loop extension.
The latter is needed for a comparison with the NLO gauge-independent result.

\subsection{Model description}
The Lagrangian of our model is given by
\begin{equation}
 \mathcal L=-\frac14X_{\mu\nu}X^{\mu\nu}-(D_\mu\Phi)^*D^\mu\Phi-V_0(\Phi) +\mathcal L_{\rm gf}+\mathcal L_{\rm ghost}+\mathcal L_{\rm rad} \, ,
 \label{eq:LagAbelian}
\end{equation}
where
\begin{equation}
 D_\mu=\partial_\mu-ig_DX_\mu\, ,
 \quad
 V_0(\Phi)=-\mu^2|\Phi|^2+\lambda|\Phi|^4\, .
 \label{eq:treepotPhi}
\end{equation}
Here $\Phi$ is the Higgs scalar charged under $U(1)_D$, and $X_\mu$ is the gauge boson of $U(1)_D$~\cite{Li:2025DarkHiggsModel}.
We take $\mu^2>0$ and $\lambda>0$.
With a real background $\phi$, Higgs field can be expanded as
\begin{equation}
 \Phi=\frac{\phi+h+i\chi}{\sqrt2}\, ,
 \label{eq:AH_background}
\end{equation}
and the tree-level potential become
\begin{equation}
 V_0(\phi)=-\frac12\mu^2\phi^2+\frac14\lambda\phi^4\, .
 \label{eq:AH_TLpotential}
\end{equation}

The tree-level vacuum expectation value (VEV) is $v_0=\mu/\sqrt\lambda$. 
And the tree-level mass squared are given by
\begin{equation}
m_{h,0}^2=2\mu^2\, ,  \quad  m_{X,0}^2=g_D^2v_0^2  \, .
 \label{eq:AH_TLmass}
\end{equation}

The renormalized inputs are $\{\mu^2,\lambda,g_D\}$ in the $\overline{\rm MS}$ scheme at renormalization scale $Q$.

We use a background 't~Hooft $R_\xi$ gauge.
For a homogeneous background, the gauge-fixing and ghost terms are
\begin{align}
 \mathcal L_{\rm gf}
 &=-\frac{1}{2\xi}
   \left(\partial_\mu X^\mu-\xi g_D\phi\chi\right)^2\, ,
 \label{eq:AH_gaugefix}\\\
 \mathcal L_{\rm ghost}
 &=\bar c\left[
   \partial_\mu\partial^\mu
   -\xi g_D^2\phi(\phi+h)
   \right]c\, .
 \label{eq:AH_ghost}
\end{align}
This choice removes the quadratic gauge--Goldstone mixing.
We will scan $\xi$ in the range $[0,\, 20]$ to show the gauge dependence in the conventional method. 

The background field dependent squared masses are
\begin{equation}
 \begin{aligned}
 m_h^2&=-\mu^2+3\lambda\phi^2,
 &m_\chi^2&=-\mu^2+\lambda\phi^2+\xi g_D^2\phi^2,\\
 m_X^2&=g_D^2\phi^2,
 &m_{\rm gf}^2&=m_c^2=\xi g_D^2\phi^2.
 \end{aligned}
 \label{eq:massset}
\end{equation}
The gauge-fixing mode with mass $m_{\rm gf}$ is distinct from the electric gauge mode in the plasma.
Table~\ref{tab:AH_modes} gives the inner d.o.f. $n_i$ for different modes.

\begin{table}[htb]
 \centering
 \begin{tabular}{lccc}
  \toprule
  Mode & Mass squared & $n_i$ & $c_i$\\
  \midrule
  Radial scalar $h$ & $-\mu^2+3\lambda\phi^2$ & $1$ & $3/2$\\
  Goldstone $\chi$ & $-\mu^2+\lambda\phi^2+\xi g_D^2\phi^2$ & $1$ & $3/2$\\
  Vector boson & $g_D^2\phi^2$ & $3$ & $5/6$\\
  Gauge-fixing mode & $\xi g_D^2\phi^2$ & $1$ & $3/2$\\
  Complex ghost & $\xi g_D^2\phi^2$ & $-2$ & $3/2$\\
  \bottomrule
 \end{tabular}
 \caption{Spectrum in the background $R_\xi$ gauge.
 The constants $c_i$ refer to $\overline{\rm MS}$ subtraction.
 The vector entry contains the three modes transverse to the Euclidean four-momentum.
 At finite temperature they split into two spatial modes and one electric mode.}
 \label{tab:AH_modes}
\end{table}

The last term $\mathcal L_{\rm rad}$ in Lagrangian~\eqref{eq:LagAbelian} contains all the fields that remain massless during the phase transition. 
For example, if the Abelian Higgs model induce a dark sector phase transition before the standard model (SM) electroweak symmetry breaking, then $\mathcal L_{\rm rad}$ will just be $\mathcal L_{\rm SM}$. 
$\mathcal L_{\rm rad}$ contribute a field-independent component to the free energy density
\begin{equation}
 \mathcal F_{\rm rad}(T)=-\frac{\pi^2}{90}g_{\rm rad}T^4\, .
 \label{eq:AH_radiation}
\end{equation}
Here $g_{\rm rad}$ counts effective massless d.o.f. in $\mathcal L_{\rm rad}$.
In our following analysis, we will treat $g_{\rm rad}$ as an independent input parameter. 
And it should be noticed that the Hubble expansion rate can be fixed with a certain value of $g_{\rm rad}$:
\[ H(T) = 1.66 \frac{T^2}{M_{\rm Pl}} \sqrt{g_\ast} =  1.66 \frac{T^2}{M_{\rm Pl}} \sqrt{  g_{\rm rad} + 4  }  \, . \]
with the "4" coming from the Abelian Higgs sector. 

\subsection{One-loop potential and thermal resummation \label{sec:model_oneloop}}

The conventional one-loop effective potential is
\begin{equation}
 V_{\rm conv}^{[1]}(\phi,T;\xi)
 =V_0+V_1^{T=0}+V_1^{T\ne0}+V_{\rm ring}
 +\mathcal F_{\rm rad}.
 \label{eq:Veffloop}
\end{equation}
The loop label ``$[1]$'' includes the ring resummation.
$V_0$ is already given in~\eqref{eq:AH_TLpotential}.
Using Table~\ref{tab:AH_modes}, the vacuum and thermal terms are
\begin{align}
 V_1^{T=0}
 &=\sum_i\frac{n_i m_i^4}{64\pi^2}
   \left[\ln\frac{|m_i^2|}{Q^2}-c_i\right]\, ,
 \label{eq:CWterm}\\
 V_1^{T\ne0}
 &=\frac{T^4}{2\pi^2}\sum_i n_i\,
   \operatorname{Re}J_B(m_i^2/T^2)\, ,
 \label{eq:thermalterm}\\
 J_B(y)&=\int_0^\infty dx\,x^2
 \ln\!\left(1-e^{-\sqrt{x^2+y}}\right)\, .
 \label{eq:AH_JB}
\end{align}
The masses in these two terms are not thermally shifted, they are just field dependent masses given in~\eqref{eq:massset}.
For negative mass squared, we use the real part of the principal analytic continuation.
%This prescription does not mean that the imaginary part is physically absent.
%It is also not the replacement $m_i^2\to|m_i^2|$ inside $J_B$.
%The same continuation must be used in the ring and two-loop terms.
%Regions with large imaginary contributions or uncontrolled infrared corrections require a separate reliability check.

We resum the static scalar modes and the static electric gauge mode using the Arnold--Espinosa method~\cite{Arnold:1992rz,Su:2021HiggsFactories}.
For the field content in Eq.~\eqref{eq:LagAbelian}, the leading screening thermal masses are
\begin{equation}
 \Pi_\phi=\left(\frac\lambda3+\frac{g_D^2}{4}\right)T^2\, ,
 \qquad
 \Pi_L=\frac{g_D^2}{3}T^2\, .
 \label{eq:AH_screening}
\end{equation}
Define $M_h^2=m_h^2+\Pi_\phi$, $M_\chi^2=m_\chi^2+\Pi_\phi$, and $M_L^2=m_X^2+\Pi_L$.
Then
\begin{equation}
 V_{\rm ring}
 =-\frac{T}{12\pi}\operatorname{Re}
 \left[
 (M_h^2)^{3/2}-(m_h^2)^{3/2}
 +(M_\chi^2)^{3/2}-(m_\chi^2)^{3/2}
 +(M_L^2)^{3/2}-(m_X^2)^{3/2}
 \right].
 \label{eq:ringterm}
\end{equation}
%There is only one electric contribution in this expression.
%The two spatial gauge modes have no leading Debye mass.
%The gauge-fixing mode and ghosts are not assigned an independent thermal mass.
Replacing masses throughout both one-loop terms would define a different resummation prescription and must not be combined with Eq.~\eqref{eq:ringterm}.

We retain the field-independent thermal terms in Eq.~\eqref{eq:Veffloop}, since they contribute to the pressure and enthalpy of each phase. 
As a check on the counting of degrees of freedom, consider the massless, noninteracting limit. 
At $\phi=0$, setting $\mu=0$ and taking $g_D,\lambda\to0$ gives
\[
 V(0,T)=-\frac{\pi^2}{90}(4+g_{\rm rad})T^4 \, ,
\]
where the Abelian Higgs sector contributes two real scalar degrees of freedom and two gauge polarizations. 
At finite $g_D$ and $\lambda$, thermal screening persists even when $\phi=\mu=0$. 
In particular, Eq.~\eqref{eq:ringterm} then contributes
\[
 V_{\rm ring}(0,T)
 =-\frac{T}{12\pi}
   \left[2(\Pi_\phi)^{3/2}+(\Pi_L)^{3/2}\right] \, ,
\]
where $\Pi_\phi$ and $\Pi_L$ are the scalar and electric screening masses squared, respectively. 
The ideal-gas expression is therefore the leading term of the weak-coupling expansion.

\subsection{Two-loop extension \label{sec:model_twoloop}}

The one-loop potential with ring resummation already contains some contributions from higher-loop diagrams.
But it does not contain the full two-loop result.
We therefore add the explicit two-loop diagrams and subtract the thermal mass insertions already included in the one-loop resummation.

All loop momenta in this subsection are Euclidean.
With $d=3-2\epsilon$ spatial dimensions, we define the sum-integral as
\begin{equation}
 \sumint_P\equiv
 T\sum_{n\in\mathbb Z}
 \left(\frac{e^{\gamma_E}Q^2}{4\pi}\right)^\epsilon
 \int\frac{d^{3-2\epsilon}\boldsymbol p}{(2\pi)^{3-2\epsilon}}\, , 
 \quad {\rm with} \, \,  P=(2\pi nT,\boldsymbol p)\, .
 \label{eq:AH_summeasure}
\end{equation}
Here $Q$ is the renormalization scale.
We use $P$ and $K$ for independent loop momenta, so that $\sumint_{P,K}$ denotes two independent sum-integrals.
The scalar and ghost propagators are
\begin{equation}
 G_a(P)=\frac{1}{P^2+m_a^2+\delta_{P_0,0}\Pi_\phi}
 \quad(a=h,\chi)\, ,
 \qquad
 G_c(P)=\frac{1}{P^2+m_c^2}\, .
 \label{eq:AH_scalarprop}
\end{equation}
The Kronecker delta restricts the thermal mass shift to the zero mode, because only the zero mode suffers from the thermal infrared divergence.
$\Pi_\phi$ is the screening thermal mass given in~\eqref{eq:AH_screening}. 
The gauge propagator is given by
\begin{equation}
 [D^{-1}(P)]_{\mu\nu}
 =(P^2+m_X^2)\delta_{\mu\nu}
 -(1-\xi^{-1})P_\mu P_\nu
 +\delta_{P_0,0}\Pi_L\delta_{\mu0}\delta_{\nu0}\, .
 \label{eq:AH_vectorprop}
\end{equation}
For $P_0=0$, only the electric component $D_{00}$ contains thermal mass shift $\Pi_L$.

The two-loop effective potential contains ``8'' and sunset diagrams.
``8'' diagrams are induced by quartic vertex; sunset diagrams are induced by two cubic vertices.
The corresponding Euclidean interactions are
\begin{align}
 \mathcal L_{3,E}={}&
 \lambda\phi h(h^2+\chi^2)
 +g_D^2\phi hX_\mu X_\mu
 +g_DX_\mu(\chi\partial_\mu h-h\partial_\mu\chi)
 +\xi g_D^2\phi h\bar c c\, ,
 \label{eq:AH_cubic_vertices}\\
 \mathcal L_{4,E}={}&
 \frac\lambda4(h^2+\chi^2)^2
 +\frac{g_D^2}{2}X_\mu X_\mu(h^2+\chi^2)\, .
 \label{eq:AH_quartic_vertices}
\end{align}
There are no pure gauge self-interactions in this Abelian theory.
The graph sum follows from $\langle S_4\rangle-\tfrac12\langle S_3^2\rangle$, divided by the Euclidean spacetime volume.
Only connected, one-particle-irreducible (1PI) contractions enter the effective potential.

Finite temperature changes the 4-dimensional loop integral into the sum-integral defined in Eq.~\eqref{eq:AH_summeasure}.
The vertices and symmetry factors are unchanged.
We define following thermal loop functions
\begin{align}
I_a&=\sumint_P G_a(P)\,  \quad(a=h,\chi,c)\, ,  \nonumber\\
I_X&= \sumint_P D_{\mu\mu}(P)\, , \nonumber\\
H_{ijk}&=\sumint_{P,K}G_i(P)G_j(K)G_k(P+K)\, \quad(i,j,k=h,\chi,c)\, ,  \nonumber\\
H_{XXh}&=\sumint_{P,K} D_{\mu\nu}(P)D_{\mu\nu}(K)G_h(P+K)\, , \nonumber\\
H_{Xh\chi}&=\sumint_{P,K} (P-K)_\mu(P-K)_\nu D_{\mu\nu}(P+K)G_h(P)G_\chi(K)\, . 
 \label{eq:AH_loop_functions}
\end{align}
%These expressions already include both vacuum and thermal contributions.
Then the unrenormalized graph sum is
\begin{align}
 V_{2,\rm graphs}={}&
 \frac\lambda4\left(3I_h^2+2I_hI_\chi+3I_\chi^2\right)
 +\frac{g_D^2}{2}(I_h+I_\chi)I_X
 \nonumber\\
 &-\lambda^2\phi^2\left(3H_{hhh}+H_{h\chi\chi}\right)
 -g_D^4\phi^2H_{XXh}
 -\frac{g_D^2}{2}H_{Xh\chi}
 +\frac{\xi^2g_D^4\phi^2}{2}H_{hcc}\, .
 \label{eq:AH_V2graphs}
\end{align}
The first line contains the ``8'' graphs.
The second line contains the scalar, gauge, and ghost sunsets.
The last sign includes the closed ghost loop.
The graph content follows the background-$R_\xi$ calculation, with the thermal propagators specified above~\cite{Martin:2018gauge,Hirvonen:2021zej}.

Both ``8'' and sunset diagrams can contribute to the thermal self-energy of a soft static mode. 
The hard subdiagram is a tadpole with one nonzero Matsubara propagator in the "8" diagram, and a loop with two nonzero Matsubara propagators in the sunset diagram. 
The leading local parts of these self-energies that enter the screening masses are already included in the ring-resummed one-loop potential. 
So, in order to avoid double-counting, we can remove these overlaps by using a subtraction term
\begin{equation}
 V_{\rm sub}
 =-\frac12\Pi_\phi\left(I_h^{(0)}+I_\chi^{(0)}\right)
  -\frac12\Pi_L I_L^{(0)}\, , 
 \qquad
 I_a^{(0)}=T\int_{\boldsymbol p}\frac{1}{\boldsymbol p^2+M_a^2}\, ,
 \quad \text{with} \quad a=h,\chi,L\, .
 \label{eq:AH_thermal_subtraction}
\end{equation}
The spatial measure is that of Eq.~\eqref{eq:AH_summeasure}, without the Matsubara sum.
The masses in this insertion are the resummed masses $M_a$.
For positive masses, dimensional regularization gives $I_a^{(0)}=-TM_a/(4\pi)$.
The superscript $(0)$ denotes the zero Matsubara mode, not the zero-temperature integral.

At one loop, the ultraviolet counterterms are implicit in the finite Coleman--Weinberg potential in Eq.~\eqref{eq:CWterm}, which is obtained by combining the regulated zero-temperature determinant with the one-loop $\overline{\mathrm{MS}}$ counterterm before taking $\epsilon\to0$. 
In terms of regulated quantities, that result means
\begin{equation}
 V_{1,\rm ren}^{T=0}
 =\lim_{\epsilon\to0}
 \left[V_{1,\rm reg}^{T=0}+V_{{\rm ct},1}\right].
 \label{eq:AH_one_loop_renormalization}
\end{equation}
Thus $V_{{\rm ct},1}$ must not be added again to the finite one-loop formula.
The one-loop thermal part is ultraviolet finite before thermal resummation.
At two-loop order, insertions of the one-loop counterterms cancel the subdivergences of the two-loop graphs, and local two-loop counterterms cancel the remaining overall ultraviolet poles. 
We denote the ultraviolet counterterm contributions at two-loop order by $V_{{\rm ct},2}$.
They include one-loop counterterm insertions into one-loop graphs and the two-loop local counterterms.
The renormalization of the added and subtracted screening terms is included as well.
Subdivergences and overall divergences are removed in the stated $\overline{\rm MS}$ scheme.
No new adjustable finite parameters are introduced~\cite{Funakubo:2012two}.

Combining the three contributions discussed above, we obtain the conventional two-loop effective potential
\begin{align}
 V_{\rm conv}^{[2]}
 &=V_{\rm conv}^{[1]}+ V_{2,\rm graphs}+V_{\rm sub}+V_{{\rm ct},2} \, . 
 \label{eq:AH_Vconv2} 
\end{align}
Here $V_{\rm conv}^{[1]}$ is the one-loop potential with the ring term already included.
The explicit graphs $V_{2,\rm graphs}$ supply the two-loop contributions, $V_{\rm sub}$ removes the resummation overlap, and $V_{{\rm ct},2}$ removes ultraviolet divergences.
And it should be noticed that the field-independent terms have been included in $V_{\rm conv}^{[1]}$. 

\subsection{Phase and nucleation inputs in the conventional method \label{sec:model_conventional}}

The hydrodynamic calculation needs two inputs: the free energy of each phase and the nucleation temperature.
The potential determines the first input for homogeneous phases.
The second also depends on the spatial variation of the nucleating bubble.

\medskip
\noindent
\textit{Phase free energies.}
For each $\xi$, the conventional prescription minimizes the chosen truncated potential directly.
For $L=1,2$, it defines
\begin{equation}
 \partial_\phi V_{\rm conv}^{[L]}(\phi_\pm^{[L]},T;\xi)=0\, ,
 \qquad
 \mathcal F_\pm^{[L]}(T;\xi)
 =V_{\rm conv}^{[L]}(\phi_\pm^{[L]}(T;\xi),T;\xi)\, .
 \label{eq:AH_conventional_minima}
\end{equation}
We follow each local minimum continuously in temperature.
The phase free energies then give the pressure, entropy, enthalpy, and sound speed as in Sec.~\ref{sec:bw_basic}.
Their temperature derivatives include the temperature dependence of the thermal masses and loop functions.
A background-field minimum is not itself a gauge-invariant observable.
Direct minimization also retains some higher-order terms through the shifted minimum.

\medskip
\noindent
\textit{LO nucleation rate.}
In the conventional LO prescription, we use the ring-resummed one-loop potential $V_{\rm conv}^{[1]}$. 
For a radial field configuration $\varphi(r)$, define the three-dimensional action
\begin{equation}
 S_{3,\rm can}^{[L]}[\varphi;T]
 =4\pi\int_0^\infty dr\,r^2
 \left[
  \frac12\left(\frac{d\varphi}{dr}\right)^2
  +V_{\rm conv}^{[L]}(\varphi,T;\xi)
  -V_{\rm conv}^{[L]}(\phi_+^{[L]}(T),T;\xi)
 \right]\, ,
 \qquad L=1,2\, .
 \label{eq:AH_spatial_action}
\end{equation}
The subscript ``can'' denotes the canonical kinetic term $\frac12(d\varphi/dr)^2$. 
For each $L$, the canonical $O(3)$ bounce $\phi_b^{[L]}(r;T)$ is a stationary configuration of $S_{3,\rm can}^{[L]}[\varphi;T]$. 
It satisfies Eq.~\eqref{eq:bounce_eom_new} with $V_{\rm eff}=V_{\rm conv}^{[L]}$, $\phi_b^{[L]\prime}(0)=0$, and $\phi_b^{[L]}(\infty)=\phi_+^{[L]}(T)$.

The LO exponent is the action evaluated on the one-loop bounce,
\begin{align}
 B^{[1]}(T)
 &=\frac{S_{3,\rm can}^{[1]}[\phi_b^{[1]};T]}{T}
 \notag\\
 &=\frac{4\pi}{T}\int_0^\infty dr\,r^2
 \left[
  \frac12\bigl(\phi_b^{[1]\prime}\bigr)^2
  +V_{\rm conv}^{[1]}(\phi_b^{[1]},T;\xi)
  -V_{\rm conv}^{[1]}(\phi_+^{[1]}(T),T;\xi)
 \right].
\end{align}
With the prefactor approximation of Eq.~\eqref{eq:Gamma_nucl_new}, the LO rate is
\begin{equation}
 \Gamma_{\rm conv}^{[1]}(T)
 \simeq T^4\left(\frac{B^{[1]}(T)}{2\pi}\right)^{3/2}
 e^{-B^{[1]}(T)}.
\end{equation}

\medskip
\noindent
\textit{NLO nucleation rate.}
In the conventional NLO prescription, we first solve for the canonical bounce $\phi_b^{[2]}$ using the two-loop potential $V_{\rm conv}^{[2]}$ and its false-phase minimum $\phi_+^{[2]}(T)$.
We then include the leading loop correction to the gradient energy.
The effective potential describes homogeneous fields, whereas the bounce probes the spatial-momentum dependence of the effective action. 
Thus we should consider the correction to canonical kinetic term, which comes from a field strength renormalization coefficient $Z_g$, in the NLO calculation. 
Power counting shows $(\partial_r\phi_b)^2\sim g_D^3T^4$ and $Z_g\sim g_D$, so $\frac12 Z_g(\partial_r\phi_b)^2$ contributes at order $g_D^4T^4$ to the action density, the same order as the NLO potential terms.
The leading high-temperature coefficient is
\cite{Lofgren:2021ogg,Hirvonen:2021zej}
\begin{equation}
 Z_g(\phi,T)=\frac{g_DT}{48\pi}
 \left[-\frac{22}{\phi}
 +\frac{\phi^2}{(\phi^2+T^2/3)^{3/2}}\right].
 \label{eq:AH_Zg}
\end{equation}

We evaluate the kinetic correction as a first-order insertion on $\phi_b^{[2]}$. The canonical action is stationary on this profile, so the change in the profile induced by $Z_g$ affects the action only beyond first order in the insertion. 
The resulting action is
\begin{equation}
 S_{3,\rm conv}^{[2]}(T)
 =S_{3,\rm can}^{[2]}[\phi_b^{[2]};T]
 +2\pi\int_0^\infty dr\,r^2
  Z_g(\phi_b^{[2]},T)\bigl(\phi_b^{[2]\prime}\bigr)^2 .
 \label{eq:AH_action_conv2}
\end{equation}
Using the same prefactor approximation, we obtain
\begin{equation}
 \Gamma_{\rm conv}^{[2]}(T)
 \simeq T^4\left(\frac{B^{[2]}(T)}{2\pi}\right)^{3/2}
 e^{-B^{[2]}(T)}\, ,
 \quad
 B^{[2]}(T)=\frac{S_{3,\rm conv}^{[2]}(T)}{T}\, .
\end{equation}
For each prescription, we determine $T_N$ from Eq.~\eqref{eq:nucleation_integral} using the corresponding rate and critical temperature.

%%%%%%%%%%%%%%%%%%%%%%%%%%%%%%%%%%%%
\section{The gauge dependence of bubble wall velocity \label{sec:bw_dep}}
%%%%%%%%%%%%%%%%%%%%%%%%%%%%%%%%%%%%

We now apply the conventional method described in the last section to the model described in  Sec.~\ref{sec:model} to show the gauge dependence through the entire LTE calculation. 
%The numerical results are organized into three steps: the pressure, energy-density and enthalpy discontinuities; the nucleation temperature and the two thermodynamic parameters entering the approximate velocity fit; and the stationary velocity obtained from the full EOS.
We will present the calculation results for both one-loop and two-loop.
Throughout this section, the total effective degrees of freedom of radiation is fixed to $g_*=100$, and we will scan the gauge fixing parameter in range $0\leq\xi\leq20$. 

The renormalized input parameters are listed in Table~\ref{tab:IV_parameters}. 
For each benchmark, renormalization scale $Q$ is given by
\begin{equation}
 T_0=\frac{\mu}{\sqrt{\lambda/3+g_D^2/4}}\, ,\quad
 Q=4\pi e^{-\gamma_E}T_0\, .
 \label{eq:IV_fixed_scale}
\end{equation}
The tree-level zero-temperature vacuum expectation value $v_0$ has been used as the renormalization scale in some works~\cite{Ertas:2021HotDarkSectors}. 
Here we choose $Q$ using the hard thermal scale. 
The bosonic nonzero Matsubara modes generate the logarithm $L_b(Q,T)=2\ln[Q/(4\pi e^{-\gamma_E}T)]$ in the $\overline{\mathrm{MS}}$ scheme~\cite{Arnold:1992rz,Hirvonen:2021zej}.
We take as our reference temperature $T_0$, at which the leading thermally corrected scalar mass squared at the origin vanishes.
Equation~\eqref{eq:IV_fixed_scale} then gives $L_b(Q,T)=2\ln(T_0/T)$, which vanishes at $T_0$ and has magnitude below $0.07$ at the nucleation temperatures in our scan. 
%For each benchmark, we keep $Q$ and the renormalized input parameters fixed throughout the temperature and gauge-parameter scans.

\begin{table}[!htbp]
 \centering
 \begin{tabular}{lcccc}
  \toprule
  Benchmark & $g_D$ &  $\lambda$ & $\mu\,[\mathrm{GeV}]$ & $Q\,[\mathrm{GeV}]$ \\
  \midrule
 BP1 & $0.11$ & $3.1678\times 10^{-4}$ & $30$ & $3783$ \\
 BP2 & $0.17$ & $8.3521\times 10^{-4}$ & $2$ & $162.9$ \\
  \bottomrule
 \end{tabular}
 \caption{Renormalized inputs for two benchmark points. We also fix total radiative d.o.f. to $g_*=100$. 
 The scale $Q$ is fixed by Eq.~\eqref{eq:IV_fixed_scale}.}
 \label{tab:IV_parameters}
\end{table}

We implement the effective potential, phase tracing, and nucleation integral in our numerical code. 
For the bounce calculation, we use the single-field shooting routine of \texttt{CosmoTransitions}~\cite{Wainwright:2011kj} to initialize our collocation solution of the canonical $O(3)$ boundary-value problem.
We evaluate the action on the refined profile, integrate its asymptotic tail analytically for the canonical action, and include
the kinetic correction separately in the two-loop prescription.

\subsection{Pressure, energy, and enthalpy discontinuities}

\begin{figure}[!htbp]
 \centering
 \includegraphics[width=0.9\textwidth]{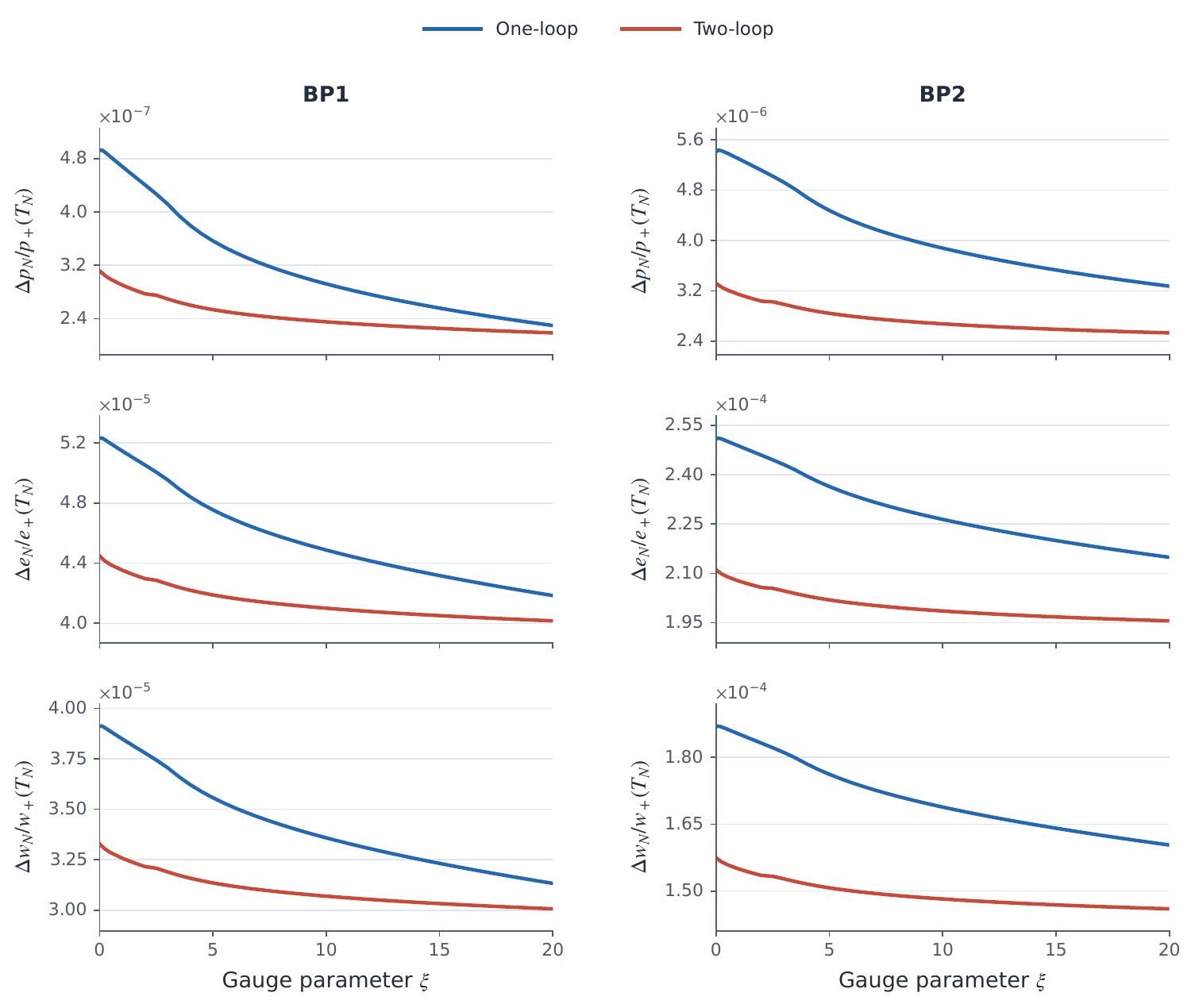}
 \caption{Relative discontinuities in pressure (top), energy density (middle), and enthalpy density (bottom) at nucleation for BP1 (left) and BP2 (right). Each discontinuity is normalized to the corresponding quantity in the $+$ phase. Both phases are evaluated at the nucleation temperature $T_N(\xi)$ of the corresponding prescription. Blue and red curves show the one-loop and two-loop results, respectively. }
 \label{fig:IV_discontinuities}
\end{figure}

In this subsection we present the discontinuities of pressure, energy, and enthalpy. 
These discontinuities are defined as
\begin{align}
 \Delta p_N =p_-(T_N)-p_+(T_N)\, ,
 \Delta e_N =e_+(T_N)-e_-(T_N)\, ,
 \Delta w_N =w_+(T_N)-w_-(T_N)\, .
 \label{eq:IV_jump_conventions}
\end{align}

Figure~\ref{fig:IV_discontinuities} shows the relative discontinuities $\Delta p_N/p_+(T_N)$, $\Delta e_N/e_+(T_N)$, and $\Delta w_N/w_+(T_N)$. 
For each value of $\xi$ and each perturbative prescription, both phases are evaluated at the corresponding nucleation temperature $T_N(\xi)$. 
The common radiation contribution cancels in the numerators and is included in the $+$ phase denominators. 
So one could expect that these $\xi$-dependent changes can be amplified if we consider a smaller $g_*$.

Both 1-loop and 2-loop results exhibit gauge dependence. 
Changing $\xi$ changes the conventional phase free energies directly and also changes the reference temperature through the nucleation calculation. 
The plotted variation therefore contains both effects. 
For $\Delta p_N/p_+(T_N)$, $\Delta e_N/e_+(T_N)$, $\Delta w_N/w_+(T_N)$, the percentage changes from $\xi=0$ to $\xi=20$, relative to their values at $\xi=0$, are $-53.36\%$, $-20.00\%$, $-19.90\%$ at one loop and $-29.93\%$, $-9.73\%$, $-9.68\%$ at two loops for BP1, and $-39.49\%$, $-14.35\%$, $-14.16\%$ at one loop and $-23.69\%$, $-7.38\%$, $-7.29\%$ at two loops for BP2.
Including two-loop terms reduces the magnitude of the endpoint changes. 
But it does not, by itself, implement the order-by-order gauge cancellation of a strict perturbative expansion.

\subsection{Nucleation temperature, transition strength, and enthalpy ratio}

\begin{figure}[!htbp]
 \centering
 \includegraphics[width=0.9\textwidth]{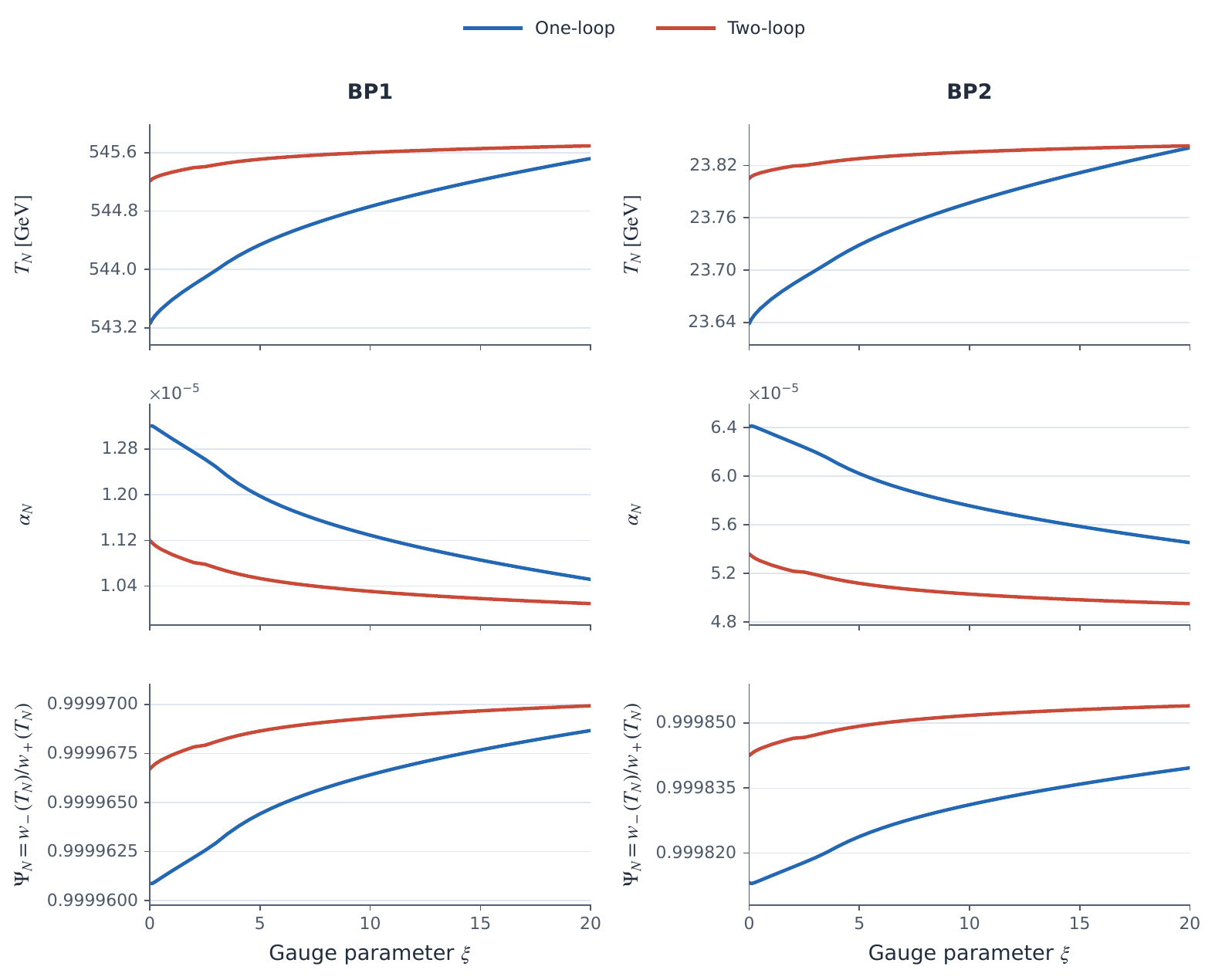}
 \caption{Conventional $T_N$, $\alpha_N$, and $\Psi_N=w_-(T_N)/w_+(T_N)$ over $0\leq\xi\leq20$. Columns correspond to BP1 and BP2. The notation $\Psi_N$ denotes an enthalpy ratio. Blue and red curves show the one-loop and two-loop results, respectively. }
 \label{fig:IV_nucleation_strength}
\end{figure}

Figure~\ref{fig:IV_nucleation_strength} combines the nucleation temperature, the strength parameter $\alpha_N$, and the enthalpy ratio $\Psi_N$ defined in Eqs.~\eqref{eq:alpha_fit_definition} and \eqref{eq:psi_fit_definition}. 
In terms of the discontinuities we have
\begin{equation}
 \alpha_N=\frac{\Delta e_N+3\Delta p_N}{3w_+(T_N)},\qquad
 \Psi_N=1-\frac{\Delta w_N}{w_+(T_N)}.
 \label{eq:IV_alpha_psi_jumps}
\end{equation}

As $\xi$ increases from $0$ to $20$ in Fig.~\ref{fig:IV_nucleation_strength}, the relative changes in $T_N$, $\alpha_N$, $\Psi_N$ for BP1 are $+0.42\%$, $-20.32\%$, $+0.00078\%$ at one loop and $+0.09\%$, $-9.87\%$, $+0.00032\%$ at two loops.
For BP2, the corresponding changes are $+0.85\%$, $-14.88\%$, $+0.00265\%$ at one loop and $+0.16\%$, $-7.63\%$, $+0.00115\%$ at two loops.
The fractional change in $\Psi_N$ is small because $\Psi_N=1-\Delta w_N/w_+(T_N)$ is close to unity.
At the common temperature $T_N$, the radiation contribution shared by the two phases cancels in $\Delta w_N$ and dominates $w_+(T_N)$.
The normalized enthalpy discontinuity $1-\Psi_N$ ranges from $3.01\times 10^{-5}$ to $1.87\times 10^{-4}$ over both benchmarks.
Thus for a smaller value of $g_*$ one can expect a stronger change in $1-\Psi_N$. 

Again, two-loop extension helps to alleviate the $\xi$-dependence. 
But the 2-loop calculation still retains some residual gauge dependence.

\subsection{Stationary wall velocity in full-EOS and two-parameter fit}

\begin{figure}[!htbp]
 \centering
 \includegraphics[width=0.9\textwidth]{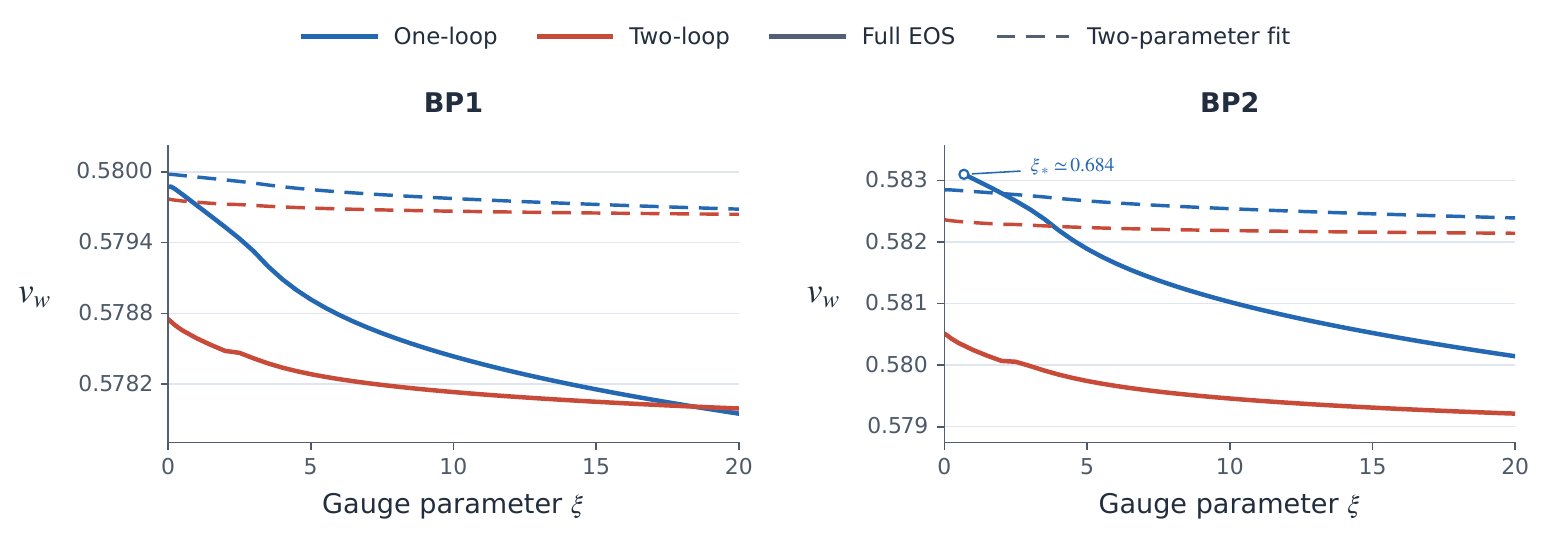}
 \caption{Stationary bubble-wall velocity $v_w$ in LTE as a function of the gauge parameter $\xi$ for BP1 (left) and BP2 (right). Solid curves show stable full-EOS solutions where a stationary root is found. Gaps indicate scan points without a resolved stable root. For BP2, the open blue circle marks the limiting one-loop point $(\xi_*,v_J)$. The solid line includes the two refined solutions at $\xi=0.6875$ and $0.75$. 
 Dashed curves show the two-parameter fit using $\alpha_N$ and $\Psi_N$ evaluated at the corresponding nucleation temperature $T_N(\xi)$. 
 Blue and red denote one-loop and two-loop thermodynamic inputs, respectively.}
 \label{fig:IV_wall_velocity}
\end{figure}

Figure~\ref{fig:IV_wall_velocity} shows the resulting bubble wall velocities. 
The solid curves are the full-EOS solutions, including the temperature-dependent sound speeds. 
The thinner dashed curves are the two-parameter fit in Eq.~\eqref{eq:vw_two_parameter_fit}, evaluated using the same $T_N$, $\alpha_N$ and $\Psi_N$ as the corresponding full calculation. 

For BP1, both one-loop and two-loop calculations give a stable stationary wall within our $\xi$ range. 
As $\xi$ increases from $0$ to $20$, $v_w$ changes from $0.57987$ to $0.57795$ ($-0.331\%$) at one loop and from $0.57875$ to $0.57799$ ($-0.131\%$) at two loops. 

For BP2 at one-loop, there is no stable $v_w$ can be found when $\xi < 0.684$. 
Many phenomenology works tend to work in the one-loop Landau-gauge ($\xi=0$), thus the gauge-artifact in this case might cause a big difference. 
At two-loop order, BP2 has a stable root at each $\xi$. 
The endpoint velocities are $0.58051$ and $0.57921$ ($-0.224\%$).

The two-parameter fit gives a velocity estimate at both endpoints in all four cases. 
Its relative changes are $-0.051\%$ and $-0.022\%$ for BP1 at one and two loops, and $-0.078\%$ and $-0.038\%$ for BP2.

The two-parameter fit of Ref.~\cite{Ai:2023see} fixes $c_{s,+}^2=c_{s,-}^2=1/3$ and depends on $\xi$ through $\alpha_N$ and $\Psi_N$ evaluated at $T_N(\xi)$. 
For both benchmarks, the interpolation in Eq.~\eqref{eq:vw_two_parameter_fit} is dominated by $v_{\rm high}$, which stays close to the template Jouguet velocity $v_J^\ast$. 
As $\xi$ increases, the decrease in $\alpha_N$ lowers the fitted velocity, while the decrease in $1-\Psi_N$ raises it. 
These two effects partially cancel.

The full-EOS solution also responds to changes in the phase pressures, enthalpies, and local sound speeds at the temperatures sampled by the fluid. 
These include the temperatures on either side of the wall, which are determined by the hydrodynamic matching. 
To separate the effect of the EOS approximation from that of the closed-form fit, we also solved the LTE equations numerically with a bag-EOS matched to the same $\alpha_N$ and $\Psi_N$ at each endpoint. 
All eight bag-EOS endpoint calculations admit a stable hybrid wall.
For BP1 at two loops, the bag-EOS velocity changes by $-0.088\%$, compared with $-0.131\%$ for the full EOS and $-0.022\%$ for the fit.

In this section, we examined the dependence of the nucleation temperature, the thermodynamic quantities, and the stationary bubble-wall velocity on the gauge-fixing parameter $\xi$ in the conventional one- and two-loop calculations. 
In the next section, we show how to organize the perturbative expansion so that the $\xi$ dependence cancels order by order, yielding gauge-independent predictions for these quantities.

\section{Gauge-independent bubble wall velocity in LTE}
\label{sec:bw_indep}

In this section we discuss how to obtain a gauge-independent $v_w$ in LTE. 
The two inputs to the LTE calculation are the phase EOS and the nucleation temperature $T_N$. 
We first obtain the gauge-independent free energy of each phase as a function of temperature. 
We then use the same thermal power counting to compute the nucleation exponent and determine $T_N$ via gauge-independent method.

\subsection{Phase thermodynamics}
\label{sec:bw_indep_thermo}

At fixed temperature the Nielsen identity for a homogeneous field reads~\cite{Nielsen:1975fs,Patel:2011th}
\begin{equation}
 \xi\partial_\xi V_{\rm eff}(\phi,T;\xi)
 =-C(\phi,T;\xi)\,\partial_\phi V_{\rm eff}(\phi,T;\xi).
 \label{eq:V_nielsen_potential}
\end{equation}
At fixed temperature $T$, let $\phi_\pm(T;\xi)$ denote the two phase minima of the exact potential.
The total gauge derivative of the free energy of either phase is
\begin{equation}
 \xi\frac{d\mathcal F_\pm(T)}{d\xi}
 =\left[\left(\xi\frac{d\phi_\pm}{d\xi}-C\right)
        \partial_\phi V_{\rm eff}\right]_{\phi_\pm}=0.
 \label{eq:V_nielsen_exact_phase}
\end{equation}
The last equality follows from the stationarity condition $\partial_\phi V_{\rm eff}=0$ in each phase. 
The Nielsen identity therefore guarantees that the exact phase free energies $\mathcal F_\pm(T)$ are independent of the gauge-fixing parameter.
In perturbation theory, this cancellation must be recovered separately at each order in the loop expansion~\cite{Li:2025DarkHiggsBounds}.

\paragraph*{Cancellation at one and two loops.}
Consider either phase at fixed temperature $T$. 
We write $\phi_\star$ for its minimum and suppress the $T$ and $\xi$ arguments. 
A prime denotes a derivative with respect to the background field $\phi$. 
The two expansions are
\begin{align}
 V_{\rm eff}(\phi)
 &= V_0(\phi)+\hbar V_1(\phi)+\hbar^2 V_2(\phi)
    +\mathcal O(\hbar^3)\, , \notag\\
 \phi_\star
 &= \phi_0+\hbar\phi_1+\hbar^2\phi_2+\mathcal O(\hbar^3)\, .
 \label{eq:V_hbar_minimum}
\end{align}
The first line is an expansion of the potential at an arbitrary background field $\phi$. 
The second is an expansion of the particular field value that solves $V_{\rm eff}'(\phi_\star)=0$.
Expanding this condition gives
\[
 0=V_0'(\phi_0)
   +\hbar\bigl[V_0''(\phi_0)\phi_1+V_1'(\phi_0)\bigr]
   +\mathcal O(\hbar^2)\, .
\]
Thus $\phi_0$ satisfies $V_0'(\phi_0)=0$, and the first shift of a minimum is
\[
 \phi_1=-\frac{V_1'(\phi_0)}{V_0''(\phi_0)}\, .
\]

The phase free energy is $V_{\rm eff}(\phi_\star)$. 
To compute it, we Taylor-expand each $V_i(\phi_\star)$ about $\phi_0$. 
Since $\phi_\star-\phi_0=\mathcal O(\hbar)$, we expand $V_0$ to quadratic order in the shift, $V_1$ to linear order, and $V_2$ to zeroth order.
The terms linear in the shift of $V_0$ vanish because $V_0'(\phi_0)=0$.
This also eliminates the term proportional to $\phi_2$, leaving
\begin{align*}
 V_{\rm eff}(\phi_\star)
 &= V_0(\phi_0)+\hbar V_1(\phi_0) \\
 &\quad+\hbar^2\left[
     V_2(\phi_0)+\phi_1 V_1'(\phi_0)
     +\frac12\phi_1^2 V_0''(\phi_0)
   \right]+\mathcal O(\hbar^3).
\end{align*}
Substituting $\phi_1$ and restoring the phase label gives
\begin{equation}
 \begin{aligned}
 \mathcal F_\pm(T)
 &=V_0(\phi_{\pm,0})+\hbar V_1(\phi_{\pm,0})\\
 &\quad+\hbar^2\left[
 V_2(\phi_{\pm,0})
 -\frac{[V_1'(\phi_{\pm,0})]^2}{2V_0''(\phi_{\pm,0})}
 \right]+\mathcal O(\hbar^3).
 \end{aligned}
 \label{eq:V_hbar_free_energy}
\end{equation}
The second term in the square brackets accounts for evaluating the potential at the shifted minimum.

Writing $C=\hbar C_1+\hbar^2 C_2+\cdots$ in the Nielsen identity
\eqref{eq:V_nielsen_potential} gives
\begin{align}
 \xi\partial_\xi V_1(\phi)
 &=-C_1(\phi)V_0'(\phi), \notag\\
 \xi\partial_\xi V_2(\phi)
 &=-C_1(\phi)V_1'(\phi)-C_2(\phi)V_0'(\phi).
 \label{eq:V_nielsen_hbar}
\end{align}
These relations hold at a general $\phi$. 
Evaluating the first at $\phi_0$ shows that the one-loop term is gauge independent.
For the two-loop term, we differentiate the first relation with respect to $\phi$ before evaluating it at $\phi_0$. 
Since $V_0'(\phi_0)=0$, this gives $\xi\partial_\xi V_1'(\phi_0)=-C_1(\phi_0)V_0''(\phi_0)$.
The leading minimum $\phi_0$ and its curvature are independent of $\xi$, so the two contributions cancel
\begin{equation}
 \xi\partial_\xi\left[
 V_2(\phi_0)-\frac{[V_1'(\phi_0)]^2}{2V_0''(\phi_0)}
 \right]
 =-C_1(\phi_0)V_1'(\phi_0)+C_1(\phi_0)V_1'(\phi_0)=0.
 \label{eq:V_nielsen_two_loop_cancel}
\end{equation}
Thus we prove that, up to 2-loop order, free energy density at each phases $F_\pm(T)$ can be gauge-independent. 

The cancellation derived above applies to the strict loop/$\hbar$ expansion. 
Near the thermal transition, the bosonic zero modes require thermal resummation, and contributions from different loop orders can enter at the same order in the thermal power counting. 
We therefore need to reorganize the expansion for a radiatively generated barrier and show below how the corresponding Nielsen identity ensures gauge independence of the phase free energies.

\paragraph*{Gauge-independent phase free energies after thermal resummation.}
Near the thermal transition, hard thermal fluctuations generate a scalar self-energy $\Pi(T)\sim g_D^2T^2$. 
For a bosonic zero mode with small spatial momentum, this correction can be comparable to its inverse propagator. 
Repeated self-energy insertions then contribute at the same order and must be resummed. 
Incorporating these insertions into thermally screened propagators provides the starting point for a consistent perturbative expansion~\cite{Lofgren:2021ogg,Hirvonen:2021zej}.

We implement the hard thermal resummation through dimensional reduction. 
Bosonic fields have Matsubara frequencies $\omega_n=2\pi nT$. 
For static observables at spatial momenta $|\mathbf p|\ll 2\pi T$, the nonzero Matsubara modes can be integrated out. 
The remaining zero modes depend only on the spatial coordinates and are described by a three-dimensional effective field theory (3d EFT). 
In the Abelian Higgs model, these modes are the scalar field, the spatial gauge field $X_{i,\rm 3d}$, and the temporal component $X_{0,\rm 3d}$, which is a scalar under spatial rotations.

We fix the EFT parameters by requiring the 3d theory to reproduce the long-wavelength static correlation functions of the 4d theory.
For example, the coefficient of $\mathbf p^2$ in the static scalar inverse propagator fixes the normalization of the 3d scalar field.
With this normalization, matching the momentum-independent part of the inverse propagator fixes the 3d scalar mass parameter $\mu_3^2$. 
Matching the scalar four-point vertex at zero external momenta similarly fixes the quartic coupling $\lambda_3$.
The matched mass parameters include the hard thermal contribution to the scalar mass and the Debye mass of $X_{0,\rm 3d}$~\cite{Hirvonen:2021zej}.

Let $\phi_{\rm 3d}\geq 0$ denote a homogeneous real background of the canonically normalized 3d scalar field. In the thermal power counting used here, the leading-order effective potential for this background is~\cite{Hirvonen:2021zej}
\[
 \begin{aligned}
 V_{\rm 3d,LO}(\phi_{\rm 3d},T)
 &=\frac{\mu_3^2}{2}\phi_{\rm 3d}^2
   +\frac{\lambda_3}{4}\phi_{\rm 3d}^4\\
 &\quad-\frac{1}{12\pi}
 \left[2(g_3\phi_{\rm 3d})^3
       +(m_D^2+h_3\phi_{\rm 3d}^2)^{3/2}\right].
 \end{aligned}
\]
where $\mu_3^2$, $\lambda_3$, and $g_3$ are the 3d matched scalar mass squared ,quartic coupling, and gauge coupling respectively. 
$m_D$ is the Debye mass of temporal gauge zero mode $X_{0,\rm 3d}$, and $h_3$ is the 3d coupling between $X_{0,\rm 3d}$ and $\phi_{\rm 3d}$. 
The cubic terms in the 2nd line are the one-loop contributions of the two spatial transverse gauge modes and the temporal gauge mode.

The 3d effective action is dimensionless, so $V_{\rm 3d}$ has mass dimension three. 
Since the free energy is $-T\ln Z$, its contribution to a phase free-energy density is $T V_{\rm 3d}$ evaluated at the corresponding phase minimum.
We therefore express the potentials in four-dimensional free-energy units and use a background of mass dimension one,
\[
 \phi=\sqrt T\,\phi_{\rm 3d}\, ,\qquad
 U_{\rm LO}(\phi,T)
 =T V_{\rm 3d,LO}\!\left(\frac{\phi}{\sqrt T},T\right)\, .
\]
This convention lets us use the same background-field units, mass relations, and bounce equations as in the conventional calculation. 
The leading matching relations are $g_3^2=h_3=g_D^2T$ and $m_D^2=g_D^2T^2/3$.
Their higher-order corrections first affect the static gauge potential at order $g_D^5T^4$. 
Using these relations, we define
\[
 \widehat m^2=\mu_3^2\, ,\qquad
 \widehat\lambda=\frac{\lambda_3}{T}\, ,\qquad
 m_X=g_D\phi\, ,\qquad
 m_L^2=g_D^2\phi^2+\frac{g_D^2T^2}{3}\, .
\]
The parameters $\widehat m^2$ and $\widehat\lambda$ are thus the matched scalar coefficients in this normalization, with mass dimension two and zero, respectively.
The masses $m_X$ and $m_L$ are those of the spatial transverse and temporal gauge modes, respectively. 
The leading potential becomes
\begin{equation}
 U_{\rm LO}(\phi,T)
 =\frac{\widehat m^2}{2}\phi^2+\frac{\widehat\lambda}{4}\phi^4
 -\frac{T}{12\pi}\left(2m_X^3+m_L^3\right)\, .
 \label{eq:V_gi_lo}
\end{equation}

The coefficients $\widehat m^2$ and $\widehat\lambda$ are fixed by matching the static scalar two- and four-point vertices.
They can be expanded as
\[
 \widehat m^2=m_{\rm th}^2+\delta m^2\, ,\qquad
 \widehat\lambda=\lambda+\delta\lambda \, .
\]
with 
\[
 m_{\rm th}^2(T)
 =-\mu^2+\left(\frac{\lambda}{3}+\frac{g_D^2}{4}\right)T^2 \, .
\]
To determine the hard matching corrections $\delta m^2$ and $\delta\lambda$, we use the four-dimensional renormalization scale $Q$ defined in Eq.~\eqref{eq:IV_fixed_scale} and denote the three-dimensional renormalization scale by $Q_3$.
The two renormalization scales can be chosen independently.
For each benchmark, we hold $Q$ fixed and set $Q_3=\kappa T$, with $\kappa$ chosen such that the LO and NLO critical  temperatures agree~\cite{Hirvonen:2021zej}.
The matching formulas use the thermal logarithm $L_b=L_b(Q,T)$ and a finite constant $c$, with $\zeta$ denoting the Riemann zeta function. 
Through order $g_D^4$, the corrections are given by~\cite{Hirvonen:2021zej}
\begin{align}
 (4\pi)^2\delta m^2
 &=-3\mu^2g_D^2L_b
 -g_D^4T^2\left[\frac29+6\left(c+\ln\frac{3T}{Q_3}\right)
 +\frac{13}{12}L_b\right]\, ,\nonumber\\
 (4\pi)^2\delta\lambda
 &=g_D^4(2-3L_b)\, ,\qquad
 c=\frac12\left[\ln\frac{8\pi}{9}
 +\frac{\zeta'(2)}{\zeta(2)}-2\gamma_E\right]\, .
 \label{eq:V_gi_matching}
\end{align}
Following the convention of Ref.~\cite{Hirvonen:2021zej}, we use the matched three-dimensional mass and quartic coupling in the LO potential of Eq.~\eqref{eq:V_gi_lo}. 
In a strict expansion in $g_D$, the hard matching corrections in Eq.~\eqref{eq:V_gi_matching} contribute
\[
  \frac{1}{2}\,\delta m^2\,\phi^2
  +\frac{1}{4}\,\delta\lambda\,\phi^4
  = \mathcal{O}(g_D^4T^4)
\]
for $\phi\sim T$, one order beyond the leading $\mathcal{O}(g_D^3T^4)$ terms. 
We retain these corrections in $\widehat m^2$ and $\widehat\lambda$ when determining the phase minima and solving the LO bounce equation. 
In particular, the matched mass accounts for the shift of the coexistence point that can affect the existence of the LO bubble near the transition.
With this convention, the hard matching corrections are already included in $U_{\rm LO}$, and $U_{\rm NLO}$ contains the remaining $\mathcal{O}(g_D^4T^4)$ contribution from the static modes.

To see why $U_{\rm LO}$ is gauge independent, consider its terms in Eq.~\eqref{eq:V_gi_lo}. 
The matched coefficients $\widehat m^2$ and $\widehat\lambda$ are independent of the four-dimensional gauge-fixing parameter through the order retained.
The static gauge-field contribution depends only on the transverse mass $m_X$ and the Debye-screened mass $m_L$, both of which are independent of the gauge-fixing parameter.
In the broken-phase counting, the leading gauge-dependent terms from the Goldstone, gauge, and ghost determinants cancel, and their gauge-dependent remainder first enters at $\mathcal{O}(g_D^4T^4)$ in $U_{\rm NLO}$. 
Thus $U_{\rm LO}(\phi,T)$ is gauge independent at fixed $\phi$, before it is evaluated at either phase minimum.

We next consider the NLO correction from the static modes.
Let $\xi_3$ denote the gauge-fixing parameter of the 3d EFT and $V_{\rm 3d,NLO}(\phi_{\rm 3d},T;\xi_3)$ its NLO potential.
Using the same normalization as for the LO term, we define $U_{\rm NLO}(\phi,T;\xi_3) =T V_{\rm 3d,NLO}(\phi/\sqrt T,T;\xi_3)$.
After including the hard corrections of Eq.~\eqref{eq:V_gi_matching} in the LO parameters, the remaining static correction follows from Eq.~(3.23) of Ref.~\cite{Hirvonen:2021zej}.\footnote{The temporal gauge zero mode has a quartic self-coupling $\kappa_3=\mathcal O(g_D^4T)$ [Eq.~(A.29) of Ref.~\cite{Hirvonen:2021zej}]. Its contribution to the potential is proportional to $T\kappa_3m_L^2$ and first enters at order $g_D^6T^4$.}
Through order $g_D^4T^4$, it is
\begin{align}
 U_{\rm NLO}(\phi,T;\xi_3)
 &=-\frac{g_D^4T^2\phi^2}{(4\pi)^2}
   \left[1-\ln\frac{4m_X^2}{Q_3^2}
   +\frac12\left(1-\ln\frac{4m_L^2}{Q_3^2}\right)\right]\nonumber\\
 &\quad-\frac{g_DT\sqrt{\xi_3}\,\phi}{8\pi}
   \left[\widehat m^2+\widehat\lambda\phi^2
   -\frac{g_D^2T}{4\pi}(2m_X+m_L)\right].
 \label{eq:V_gi_soft}
\end{align}
The last line displays the explicit dependence on $\xi_3$ at fixed $\phi$ and $T$. 
These terms have two sources. 
The mass and quartic terms in the second bracket come from expanding the one-loop Goldstone--ghost difference in the broken-phase counting at fixed nonzero $\xi_3$. 
With $m_\chi$ and $m_c$ the static Goldstone and ghost masses, this expansion starts with the term linear in $m_\chi^2-m_c^2=\widehat m^2+\widehat\lambda\phi^2$, where $m_c^2=\xi_3m_X^2$. 
The term proportional to $2m_X+m_L$ comes from static two-loop diagrams and is of the same thermal order
~\cite{Hirvonen:2021zej}.
%The retained-order potential approaches zero as $\phi\to0^+$, and we take $U_{\rm NLO}(0,T;\xi_3)=0$.

To determine whether this gauge dependence survives in the phase free energies, we start from the Nielsen identity of the 3d EFT.
For a homogeneous background, the identity is
\[
 \xi_3\partial_{\xi_3}V_{\rm 3d}
 =-C_{\rm 3d}\,\partial_{\phi_{\rm 3d}}V_{\rm 3d}\, ,
\]
where $C_{\rm 3d}$ is the Nielsen coefficient for the three-dimensional background. 
Expanding both quantities in the thermal counting, the first relation involving the NLO potential is~\cite{Hirvonen:2021zej}
\[
 \xi_3\partial_{\xi_3}V_{\rm 3d,NLO}
 =-C_3\,\partial_{\phi_{\rm 3d}}V_{\rm 3d,LO},
 \qquad C_3=\frac{g_3\sqrt{\xi_3}}{16\pi}.
\]
Here $C_3$ is the leading term of $C_{\rm 3d}$~\cite{Hirvonen:2021zej}.
At fixed $T$, the changes of normalization imply
\[
 \xi_3\partial_{\xi_3}U_{\rm NLO}
 =T\,\xi_3\partial_{\xi_3}V_{\rm 3d,NLO},
 \qquad
 \partial_{\phi_{\rm 3d}}V_{\rm 3d,LO}
 =\frac{1}{\sqrt T}\,\partial_\phi U_{\rm LO}.
\]
Thus the identity expressed in terms of $U$ and $\phi$ reads
\begin{equation}
 \xi_3\partial_{\xi_3}U_{\rm NLO}
 =-C_g\,\partial_\phi U_{\rm LO},\qquad
 C_g=\frac{g_DT\sqrt{\xi_3}}{16\pi}.
 \label{eq:V_thermal_nielsen}
\end{equation}
The coefficient transforms as $C_g=\sqrt T\,C_3$, and the gauge parameter $\xi_3$ keeps the same meaning under the field rescaling. 
Equation~\eqref{eq:V_thermal_nielsen} holds through order $g_D^4T^4$.
The hard matching terms retained in $U_{\rm LO}$ are independent of $\xi_3$, and their contribution to the right-hand side,$-C_g(\delta m^2\phi+\delta\lambda\phi^3)$, is of order $g_D^5T^4$ because $C_g=\mathcal{O}(g_DT)$.
We can also verify the identity directly. 
Taking the gauge derivative of Eq.~\eqref{eq:V_gi_soft} and comparing with the field derivative of Eq.~\eqref{eq:V_gi_lo} gives
\begin{eqnarray}
\nonumber \xi_3\partial_{\xi_3}U_{\rm NLO}
 &=-C_g\phi\left[\widehat m^2+\widehat\lambda\phi^2
 -\frac{g_D^2T}{4\pi}(2m_X+m_L)\right] \\\nonumber
 &=-C_g\,\partial_\phi U_{\rm LO}.
% \label{eq:V_gauge_soft_explicit}
\end{eqnarray}
Then we can use Eq.~\eqref{eq:V_thermal_nielsen} to prove the gauge-invariance of the phase free energies. 

Let $\phi_{\pm,0}(T)$ denote the minima of $U_{\rm LO}$, with $\phi_{+,0}=0$ in the symmetric phase. 
The leading contribution from the static potential is $U_{\rm LO}(\phi_{\pm,0},T)$, which starts at order $g_D^3T^4$. 
The static NLO correction is $U_{\rm NLO}(\phi_{\pm,0},T;\xi_3)$ at order $g_D^4T^4$.
The shift of the broken-phase minimum first changes the free energy at order $g_D^5T^4$, so both potentials are evaluated at the LO minima at NLO. 
The LO potential and its minima are gauge independent. 
At either minimum, $\partial_\phi U_{\rm LO}(\phi_{\pm,0},T)=0$, so the Nielsen identity in Eq.~\eqref{eq:V_thermal_nielsen} also makes the NLO contribution gauge independent, i.e.
\begin{eqnarray}
\xi_3\partial_{\xi_3}\left( U_{\rm LO}(\phi_{\pm,0},T) + U_{\rm NLO}(\phi_{\pm,0},T;\xi_3) \right) = 
-C_g\,\partial_\phi U_{\rm LO}(\phi_{\pm,0},T) = 0\, .    \nonumber
% \label{eq:V_gauge_soft_explicit}
\end{eqnarray}

The loop terms in $U_{\rm LO}$ and $U_{\rm NLO}$ come from the static bosonic zero modes. 
The hard modes already enter these potentials through the matched parameters, including the order-$g_D^4$ corrections in Eq.~\eqref{eq:V_gi_matching} that we retain in $U_{\rm LO}$. 
Integrating out the hard modes of the Abelian Higgs sector also produces a field-independent term, the coefficient of the unit operator in the 3d EFT~\cite{Andersen:1997scalarPressure}. 
We combine it with the ideal radiation of Eq.~\eqref{eq:AH_radiation} into the common, gauge-independent contribution $\mathcal F_{\rm hard}$.
Adding this contribution gives the full phase free energies
\begin{align}
 \mathcal F_\pm^{\rm LO}(T)
 &=\mathcal F_{\rm hard}^{\rm LO}(T)
   +U_{\rm LO}(\phi_{\pm,0},T)\, ,\nonumber\\
 \mathcal F_\pm^{\rm NLO}(T)
 &=\mathcal F_{\rm hard}^{\rm NLO}(T)
   +U_{\rm LO}(\phi_{\pm,0},T)
   +U_{\rm NLO}(\phi_{\pm,0},T;\xi_3)\, .
 \label{eq:V_gi_phase_eos}
\end{align}
Both phase free energies are thus gauge independent through NLO.

Here we provide the expressions of $\mathcal F_{\rm hard}$. 
At LO, the free-gas contribution counts $g_*=g_{\rm rad}+4=100$ degrees of freedom. 
The four Abelian Higgs degrees of freedom are the two real scalar components and the two physical gauge polarizations in the massless hard limit. 
The $\mathcal L_{\rm rad}$ contribution is the part proportional to $g_{\rm rad}$. 
Including the leading hard scalar-mass correction and the two-loop massless interaction terms gives
\[
 \mathcal F_{\rm hard}^{\rm LO}(T)
 =-\frac{\pi^2}{90}g_*T^4-\frac{\mu^2T^2}{12}
  +\frac{T^4}{144}\left(2\lambda+\frac52g_D^2\right).
\]
Here $-\mu^2$ is the tree-level scalar mass squared at $\phi=0$.
The NLO expression is cumulative. 
Its three additional terms come, respectively, from the one-loop expansion to second order in the scalar mass squared, the two-loop gauge diagrams with one scalar-mass insertion, and the massless three-loop gauge contribution. 
Near the transition $\mu^2\sim g_D^2T^2$, so all three terms are of order $g_D^4T^4$. 
The first two follow by expanding the hard one- and two-loop sum-integrals in the scalar mass squared. 
In the two-loop matching we use the 3d unit-operator subtraction of Eq.~(B.50) in Ref.~\cite{Hirvonen:2021zej}. 
The massless three-loop term follows from Eq.~(42) of Ref.~\cite{Andersen:1997scalarPressure}. 
Define $\ell_4=\ln[Q/(4\pi T)]$, $\ell_3=\ln[Q_3/(4\pi T)]$, and $r_j=\zeta'(-j)/\zeta(-j)$ for $j=1,3$. 
With $L_b=2(\ell_4+\gamma_E)$, the hard free energy used in the calculation is
\begin{align*}
 \mathcal F_{\rm hard}^{\rm NLO}(T)
 &=\mathcal F_{\rm hard}^{\rm LO}(T)
 -\frac{\mu^4 L_b}{2(4\pi)^2} -\frac{g_D^2\mu^2T^2}{12(4\pi)^2}\,B_m
       -\frac{g_D^4T^4}{144(4\pi)^2}\,B_4\, ,\\
 B_m&=6\ell_4-24\ell_3-6\gamma_E-10-12r_1\, ,\\
 B_4&=\frac{41}{3}\ell_4+72\ell_3+13\gamma_E+\frac{164}{3}
      -\frac{110}{3}r_3+\frac{328}{3}r_1\, .
\end{align*}

\paragraph*{Critical temperature and thermodynamic quantities.}
The critical temperature $T_c$ is also gauge independent through the order considered. 
It is determined by equality of the two phase free energies. 
Let $\mathcal F_\pm$ denote either the LO or the NLO free energies in Eq.~\eqref{eq:V_gi_phase_eos}, and define
\[
 \Delta\mathcal F(T;\xi_3)
 =\mathcal F_-(T;\xi_3)-\mathcal F_+(T;\xi_3)\, .
\]
The coexistence condition is $\Delta\mathcal F(T_c;\xi_3)=0$.
Allowing $T_c$ to depend on $\xi_3$ and taking the total gauge derivative of this condition gives~\cite{Patel:2011th}
\[
 0=\partial_{\xi_3}\Delta\mathcal F(T_c;\xi_3)
   +\partial_T\Delta\mathcal F(T_c;\xi_3)
      \frac{dT_c}{d\xi_3}\, .
\]
The first term vanishes through the retained order because each phase free energy is gauge independent at fixed temperature.
The coefficient of $dT_c/d\xi_3$ is the entropy-density difference,
\[
 \partial_T\Delta\mathcal F(T_c;\xi_3)
 =s_+(T_c)-s_-(T_c)\, ,
\]
where $s_\pm=-d\mathcal F_\pm/dT$. 
For a first-order transition with nonzero latent heat, this difference is nonzero. 
Hence $dT_c/d\xi_3=0$ through the retained order. 
The argument applies separately to $T_c^{\rm LO}$ and $T_c^{\rm NLO}$.

The same phase free energies determine the thermodynamic quantities
in Eq.~\eqref{eq:thermo_quant}. Their temperature derivatives follow each
phase branch, including the temperature dependence of its minimum.
For either phase, write $\phi_0(T)=\phi_{\pm,0}(T)$ in the following
equations. The total derivative therefore contains both the change
at fixed field and the motion of the LO minimum,
\[
 \frac{d}{dT}U_{\rm NLO}(\phi_0(T),T;\xi_3)
 =U_{{\rm NLO},T}
  +U_{{\rm NLO},\phi}\frac{d\phi_0}{dT}.
\]
Here we use notation $U_{{\rm NLO},T}\equiv \partial_T U_{\rm NLO}$ and $U_{{\rm NLO},\phi}\equiv \partial_\phi U_{\rm NLO}$.
In the following we also use similar notation $U_{{\rm LO},\phi T}\equiv \partial_\phi\partial_T U_{\rm LO}$ and $U_{{\rm LO},\phi\phi}\equiv \partial_\phi\partial_\phi U_{\rm LO}$.

All potential derivatives below are evaluated at $(\phi_0(T),T)$, with $\xi_3$ held fixed when taking temperature derivatives. The LO stationarity condition holds at every temperature on a smooth phase branch. 
Differentiating this condition along the branch gives
\[
 \begin{aligned}
 U_{{\rm LO},\phi}(\phi_0(T),T)&=0\, ,\\
 \frac{d}{dT}U_{{\rm LO},\phi}(\phi_0(T),T)
 &=U_{{\rm LO},\phi T}
   +U_{{\rm LO},\phi\phi}\frac{d\phi_0}{dT}=0\, .
 \end{aligned}
\]
Because $\phi_0(T)$ is gauge independent, the gauge derivative
commutes with the total temperature derivative along this branch.
Using Eq.~\eqref{eq:V_thermal_nielsen} and expanding the product
and chain rules then yields
\begin{equation}
 \begin{aligned}
 &\xi_3\partial_{\xi_3}\frac{d}{dT}
 U_{\rm NLO}(\phi_0(T),T;\xi_3)\\
 &\quad=\frac{d}{dT}
   \left[\xi_3\partial_{\xi_3}
     U_{\rm NLO}(\phi_0(T),T;\xi_3)\right]\\
 &\quad=-\frac{d}{dT}
   \left[C_g\,U_{{\rm LO},\phi}\right]\\
 &\quad=-\frac{dC_g}{dT}\,U_{{\rm LO},\phi}
   -C_g\left[
       U_{{\rm LO},\phi T}
       +U_{{\rm LO},\phi\phi}\frac{d\phi_0}{dT}
     \right]\\
 &\quad=0 \, .
 \end{aligned}
 \label{eq:V_nielsen_thermo_derivatives}
\end{equation}
Thus the NLO entropy contribution is gauge independent. 
Since this cancellation holds at every temperature on a smooth branch, one more total temperature derivative gives the corresponding zero result for quantities involving $d^2\mathcal F_\pm/dT^2$. 
Thus we prove that all the thermal quantities in Eq.~\eqref{eq:thermo_quant} are gauge independent. 

\subsection{Thermal nucleation rate}
\label{sec:bw_indep1}

Now we describe how to obtain a gauge-independent nucleation temperature $T_N$. 
As in Eq.~\eqref{eq:Gamma_nucl_new}, let $\Gamma(T)$ denote this rate per unit physical volume and unit time. 
We write it in terms of a dimensionless suppression exponent $B(T)$ and a prefactor $A(T)$,
\[
 \Gamma(T)=A(T)e^{-B(T)}.
\]
The exponent is the free-energy cost of a critical bubble divided by temperature $T$. 
The prefactor has mass dimension four and contains the remaining statistical fluctuations and the dynamical factor describing the growth of a critical fluctuation. 
Our aim is to compute the LO and NLO contributions to the exponent in the same thermal expansion as the phase free energy.
We denote these contributions by $B_0(T)$ and $B_1(T)$, respectively, so that
\[
 B(T)=B_0(T)+B_1(T)+\cdots .
\]
We will follow the dimensionally reduced Abelian Higgs calculation of Ref.~\cite{Hirvonen:2021zej}. 
The underlying power counting was introduced in Ref.~\cite{Lofgren:2021ogg}. 
Related implementations for dark-sector and electroweak phase transitions can be found in Refs.~\cite{Feng:2026Gauge,Liu:2025GaugeNucleation}.

\paragraph*{The effective action for a critical bubble.}
A bubble is a spatially varying field configuration, so its free-energy cost includes gradient terms as well as the homogeneous potentials obtained above. 
We therefore need the spatial effective action for the scalar field at the scale on which the bubble profile varies. 
The construction proceeds through three scales.

First, integrating out the nonzero Matsubara modes at the hard scale of order $\pi T$ gives the 3d EFT described in Sec.~\ref{sec:bw_indep_thermo}. 
It contains the static scalar, the spatial gauge field, and the temporal gauge field. 
The matching fixes the normalization of the static fields and gives the mass and coupling corrections in Eq.~\eqref{eq:V_gi_matching}. 
Second, the temporal gauge field has a Debye mass of order $g_DT$, and the spatial gauge field acquires a mass of the same order in the bubble interior. 
Integrating out fluctuations at this intermediate scale generates the gauge contributions to $U_{\rm LO}$ and $U_{\rm NLO}$, together with a correction to the scalar gradient energy. 
We denote this dimensionless kinetic correction by $Z_g(\phi,T)$; the full kinetic coefficient is then $1+Z_g$, and its leading expression is given in Eq.~\eqref{eq:AH_Zg}. 
Finally, the scalar profile varies on the nucleation scale, with characteristic momentum of order $g_D^{3/2}T$. 
Scalar fluctuations at this lower scale remain in the nucleation EFT. 
Their statistical fluctuation determinant belongs to the prefactor rather than to the matching contributions already included in the action.

Using the four-dimensional normalization for $\phi$, let $\mathcal S[\phi;T]$ denote the dimensionless static effective action of this nucleation EFT. 
Through NLO it is
\begin{equation}
 \mathcal S[\phi;T]=\frac{1}{T}\int d^3x
 \left[U_{\rm LO}(\phi,T)+U_{\rm NLO}(\phi,T)
       +\frac12\bigl(1+Z_g(\phi,T)\bigr)(\nabla\phi)^2+\cdots\right].
 \label{eq:V_gi_effective_action}
\end{equation}
Here $\nabla$ differentiates with respect to the spatial coordinates $\mathbf x$. 
We suppress the explicit gauge-parameter argument $\xi_3$ of the correction terms unless it is needed.
The factor $1/T$ makes $\mathcal S$ dimensionless; it plays the role of $S_3/T$ in the rate formula of Eq.~\eqref{eq:Gamma_nucl_new}. 
We denote by $\mathcal S_{\rm LO}$ the part containing the canonical gradient term and $U_{\rm LO}$, and by $\mathcal S_{\rm NLO}$ the part containing $U_{\rm NLO}$ and $Z_g$.

The critical bubble is a stationary, spatially localized saddle of this action. 
Denote its profile by $\phi_b$ and the homogeneous false-phase field by $\phi_+$. 
The action difference that supplies the exponent is
\[
 B(T)=\mathcal S[\phi_b;T]-\mathcal S[\phi_+;T]\, .
\]
Next we calculate $B(T)$ at LO and NLO. 

\paragraph*{The LO bubble and the two contributions to the exponent.}
We first determine the leading, spherically symmetric bubble profile $\phi_{b,0}(r;T)$, where $r=|\mathbf x|$ is the radial coordinate. 
A prime on this profile denotes a radial derivative, and $\phi_{+,0}=0$ is the LO symmetric-phase field.
Stationarity of $\mathcal S_{\rm LO}$ gives
\[
 \frac{d^2\phi_{b,0}}{dr^2}
 +\frac{2}{r}\frac{d\phi_{b,0}}{dr}
 =\partial_\phi U_{\rm LO}(\phi_{b,0},T)\, ,\qquad
 \phi_{b,0}'(0;T)=0\, ,\quad
 \phi_{b,0}(\infty;T)=\phi_{+,0}=0\, .
\]
This is Eq.~\eqref{eq:bounce_eom_new} with $V_{\rm eff}=U_{\rm LO}$. 
For each potential contribution, we can define the subtracted potential by
\[
 \Delta U_i(\phi,T)=U_i(\phi,T)-U_i(\phi_{+,0},T)\, ,
 \qquad i={\rm LO},{\rm NLO}\, .
\]
The LO contribution $B_0$ is the subtracted LO action on LO bubble profile $\phi_{b,0}(r;T)$. 
The NLO correction $B_1$ contains the NLO subtracted potential and kinetic insertions evaluated on the same profile~\cite{Feng:2026SupercoolPPO}:
\begin{align}
 B_0(T)&=\frac{4\pi}{T}\int_0^\infty dr\,r^2
 \left[\frac12(\phi_{b,0}')^2+
 \Delta U_{\rm LO}(\phi_{b,0},T)\right]\, ,
 \label{eq:V_gi_b0}\\
 B_1(T)&=\frac{4\pi}{T}\int_0^\infty dr\,r^2
 \left[\Delta U_{\rm NLO}(\phi_{b,0},T)
 +\frac12 Z_g(\phi_{b,0},T)(\phi_{b,0}')^2\right]\, .
 \label{eq:V_gi_b1}
\end{align}

To see why the NLO correction uses the LO profile, write
\[
 \phi_b=\phi_{b,0}+\delta\phi_b\, ,
\]
where $\delta\phi_b$ is the profile change induced by $\mathcal S_{\rm NLO}$. 
In the bubble-interior power counting, $\phi_{b,0}\sim T$, $\nabla\sim g_D^{3/2}T$, $U_{\rm LO}\sim g_D^3T^4$, $U_{\rm NLO}\sim g_D^4T^4$, and $Z_g\sim g_D$. 
The linearized bubble equation is
\[
 \left[-\nabla^2+
 U_{{\rm LO},\phi\phi}(\phi_{b,0},T)\right]\delta\phi_b
 =
 -T\left.
 \frac{\delta\mathcal S_{\rm NLO}}
      {\delta\phi(\mathbf x)}
 \right|_{\phi=\phi_{b,0}}.
\]
The operator on the left is of order $g_D^3T^2$, whereas the NLO source on the right is of order $g_D^4T^3$.
Consequently, we have 
\[
 \delta\phi_b\sim g_DT\, ,
 \quad
 \frac{\delta\phi_b}{\phi_{b,0}}\sim g_D\, .
\]
Therefore, $U_{\rm NLO}(\phi_{b,0}+\delta\phi_b,T)$ has an additional correction of order $g_D^5T^4$ compared to $U_{\rm NLO}(\phi_{b,0},T)$, which beyond the NLO correction. 

The spatial integral contributes $g_D^{-9/2}T^{-3}$ in the thermal power counting, and the action contains one more factor $1/T$. 
Thus we have 
\[
 B_0\sim g_D^{-3/2},\qquad B_1\sim g_D^{-1/2}.
\]
Having obtained the two exponent contributions, we use the prefactor estimate $A_0(T)=T^4[B_0(T)/(2\pi)]^{3/2}$ for the numerical comparison. The resulting rates are
\begin{equation}
 \Gamma_{\rm LO}\simeq A_0 e^{-B_0},\qquad
 \Gamma_{\rm NLO}\simeq A_0 e^{-(B_0+B_1)}.
 \label{eq:V_gi_rates}
\end{equation}
Here LO and NLO specify the accuracy of the nucleation exponent.
We use the same estimate $A_0(T)$ for the prefactor at both orders.
Replacing $B_0$ by $B_0+B_1$ in this prefactor would change
$\ln\Gamma_{\rm NLO}$ by
\[
 \frac{3}{2}\ln\!\left(1+\frac{B_1}{B_0}\right)
 = \mathcal O(g_D)
\]
in the thermal power counting. 
The full statistical fluctuation determinant and the dynamical prefactor are beyond the scope of these rate estimates.

\paragraph*{Gauge independence of the nucleation exponent.}
The LO potential is gauge independent, and hence so are the LO bubble profile $\phi_{b,0}$ and the leading exponent $B_0$.
To establish gauge independence of the nucleation rate, it therefore remains to show that $B_1$ is gauge independent. 
We first collect the identities needed for this proof.

Let $\mathcal C[\phi;\mathbf x]$ denote the Nielsen functional that relates a change of gauge parameter to a field redefinition. 
The spatial effective action satisfies
\begin{equation}
 \xi_3\partial_{\xi_3}\mathcal S[\phi;T] =  -\int d^3x\, \mathcal C[\phi;\mathbf x]\,
 \frac{\delta\mathcal S[\phi;T]}     {\delta\phi(\mathbf x)}\, .
 \label{eq:V_nielsen_action}
\end{equation}
Its derivative expansion contains a local coefficient $C(\phi,T;\xi_3)$ and gradient coefficients $D$ and $\widetilde D$,
\[
 \mathcal C[\phi;\mathbf x] =
 C(\phi,T;\xi_3)  +D(\phi,T;\xi_3)(\nabla\phi)^2 -\nabla\cdot  \bigl[\widetilde D(\phi,T;\xi_3)\nabla\phi\bigr] +\cdots \, .
\]
In the four-dimensional field normalization used here, their thermal orders are~\cite{Hirvonen:2021zej}
\[
 \begin{aligned}
 C&=C_g+\mathcal O(g_D^{3/2}T)\, ,
 & C_g&\sim g_DT\, ,
 \\
 D&\sim g_D^{-1}T^{-3}\, ,
 &\widetilde D&\sim g_D^{-1}T^{-2}\, .
 \end{aligned}
\]
Using $\phi\sim T$ and $\nabla\sim g_D^{3/2}T$, the two gradient terms therefore scale as
\[
 D(\nabla\phi)^2\sim g_D^2T\, ,
 \qquad
 \nabla\cdot(\widetilde D\nabla\phi)\sim g_D^2T\, .
\]
The LO functional derivative is
\[
 T\frac{\delta\mathcal S_{\rm LO}}{\delta\phi(\mathbf x)}
 =
 U_{{\rm LO},\phi}-\nabla^2\phi
 \sim g_D^3T^3\, .
\]
Thus $C_g$ multiplying this derivative contributes at order $g_D^4T^4$ to the action density, which is the order needed for $B_1$. 
The subleading local coefficient contributes from order $g_D^{9/2}T^4$, and the gradient coefficients contribute from order $g_D^5T^4$. 
The product of $C_g$ with the NLO functional derivative also starts at order $g_D^5T^4$. 
These terms are all beyond the retained order.

Keeping only the terms required at NLO, the functional identity then reduces to
\[
 \begin{aligned}
 \xi_3\partial_{\xi_3}\mathcal S_{\rm NLO}
 &=
 -\frac1T\int d^3x\,
 C_g\bigl(U_{{\rm LO},\phi}-\nabla^2\phi\bigr)
 \\
 &=
 -\frac1T\int d^3x\,
 \left[
  C_g U_{{\rm LO},\phi}
  +(\nabla C_g)(\nabla\phi)
 \right]
 \\
 &=
 -\frac1T\int d^3x\,
 \left[
  C_g U_{{\rm LO},\phi}
  +(\partial_\phi C_g)(\nabla\phi)^2
 \right],
 \end{aligned}
\]
where the second line follows by integration by parts for backgrounds with vanishing boundary terms. 
Comparing the potential and gradient terms with
$\mathcal S_{\rm NLO}$ gives
\begin{equation}
 \begin{aligned}
 \xi_3\partial_{\xi_3}U_{\rm NLO}
 &=-C_g\,U_{{\rm LO},\phi}\, ,
 \\
 \xi_3\partial_{\xi_3}Z_g
 &=-2\,\partial_\phi C_g\, .
 \end{aligned}
 \label{eq:V_nielsen_kinetic}
\end{equation}
These are the Nielsen identities at the thermal orders $g_D^4T^4$ and $g_D$, respectively.

For the present Abelian Higgs model, the leading local coefficient is~\cite{Hirvonen:2021zej}
\begin{equation}
 C_g=\frac{g_DT\sqrt{\xi_3}}{16\pi},
 \qquad
 \partial_\phi C_g=0,
 \qquad
 \xi_3\partial_{\xi_3}Z_g=0.
 \label{eq:V_nielsen_coefficient}
\end{equation}
Thus the kinetic insertion contributes to the value of $B_1$, while its explicit gauge variation vanishes at this order.

Two further relations complete the proof. 
First, the false-phase subtraction has zero gauge variation because the LO false phase is stationary,
\[
 \xi_3\partial_{\xi_3}
 U_{\rm NLO}(\phi_{+,0},T;\xi_3)
 =
 -C_g\,U_{{\rm LO},\phi}(\phi_{+,0},T)=0\, .
\]
Second, the LO bubble satisfies
\[
 U_{{\rm LO},\phi}(\phi_{b,0},T)
 =
 \nabla^2\phi_{b,0}
 =
 \frac1{r^2}\frac{d}{dr}
 \left(r^2\phi_{b,0}'\right)\, .
\]
Regularity gives $\phi_{b,0}'(0)=0$. At large radius, the positive false-phase curvature $m_f^2=U_{{\rm LO},\phi\phi}(0,T)>0$ implies $\phi_{b,0}\propto e^{-m_fr}/r$. 
Consequently,
\[
 \lim_{r\to0}r^2\phi_{b,0}'=0\, ,
 \qquad
 \lim_{r\to\infty}r^2\phi_{b,0}'=0\, .
\]

Since the LO profile is gauge independent, differentiating $B_1$ acts only on the explicit gauge dependence of its potential and kinetic insertions. 
Substituting the identities above gives
\begin{equation}
 \begin{aligned}
 \xi_3\partial_{\xi_3}B_1
 &=
 \frac1T\int d^3x\,
 \left[
  \xi_3\partial_{\xi_3}
   U_{\rm NLO}(\phi_{b,0},T;\xi_3)
  +\frac12
   \bigl(\xi_3\partial_{\xi_3}Z_g\bigr)
   (\nabla\phi_{b,0})^2
 \right]
 \\
 &=
 -\frac{C_g}{T}\int d^3x\,
 U_{{\rm LO},\phi}(\phi_{b,0},T)
 \\
 &=
 -\frac{C_g}{T}\int d^3x\,\nabla^2\phi_{b,0}
 \\
 &=
 -\frac{4\pi C_g}{T}
 \left[r^2\phi_{b,0}'\right]_0^\infty
 =0\, .
 \end{aligned}
 \label{eq:V_gi_surface}
\end{equation}
The gauge variation is therefore a surface term that vanishes at both boundaries. 
Together with the gauge independence of $B_0$ and the chosen $A_0$, this establishes gauge independence of the rate estimates through the retained order.

\subsection{Comparison with the conventional calculation}
\label{sec:numerical}

\begin{figure}[!htbp]
 \centering
 \includegraphics[width=0.9\textwidth]{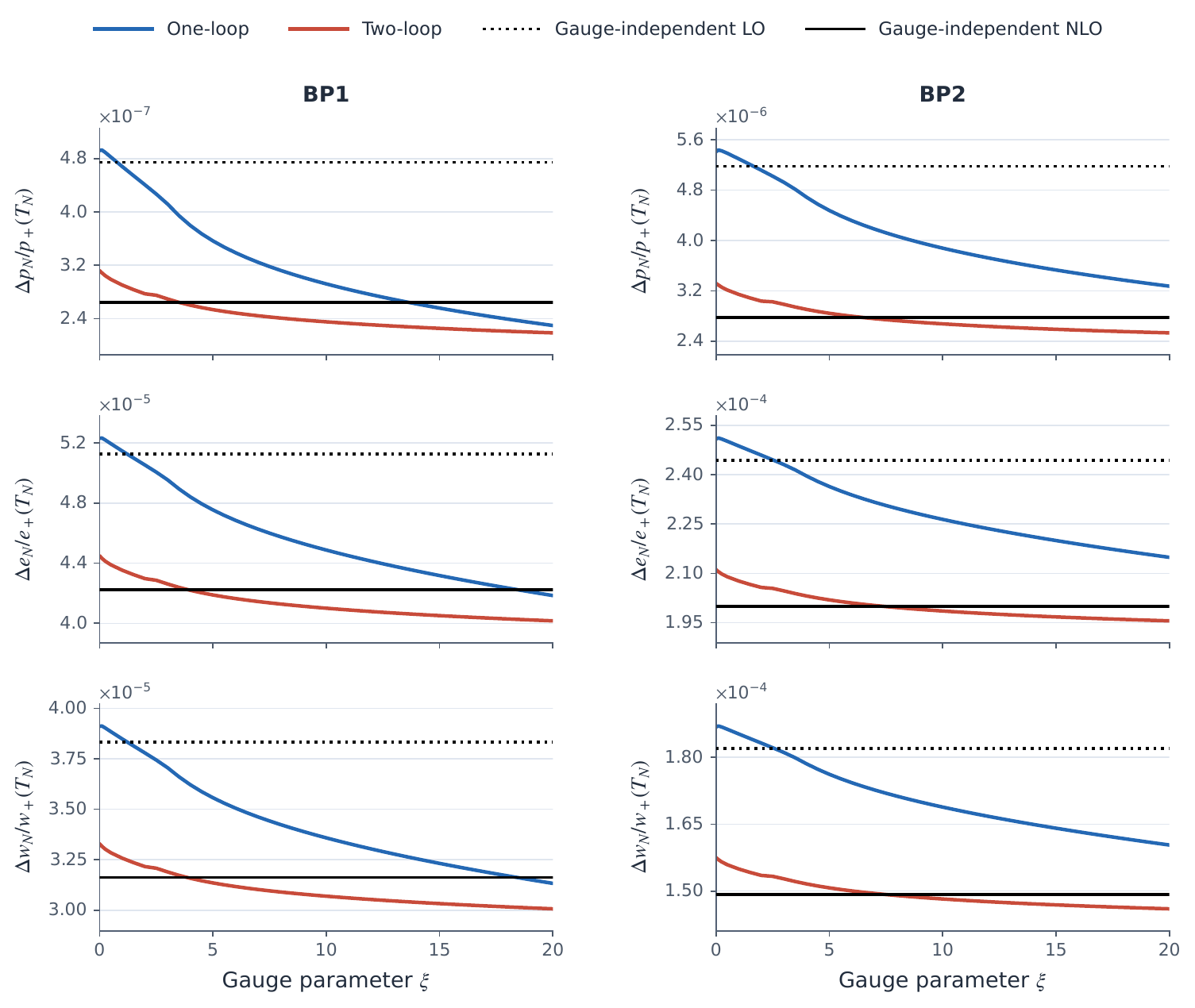}
 \caption{Relative pressure, energy-density and enthalpy-density discontinuities (top to bottom) for BP1 (left) and BP2 (right). Each discontinuity is normalized to the corresponding symmetric-phase quantity at the nucleation temperature of the same calculation. Blue and red denote the conventional one-loop and two-loop results, respectively.}
 \label{fig:VI_discontinuities}
\end{figure}

\begin{figure}[!htbp]
 \centering
 \includegraphics[width=0.9\textwidth]{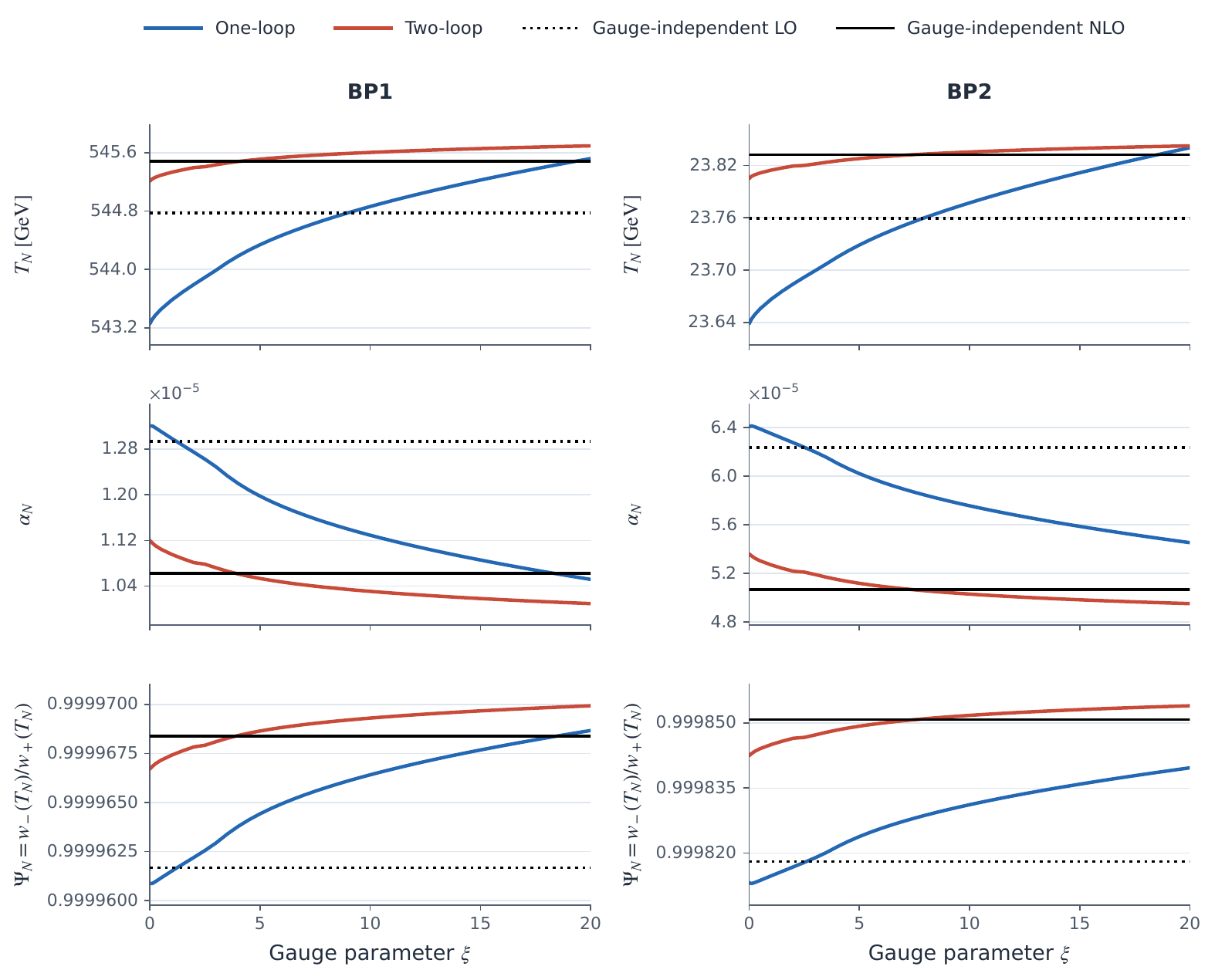}
 \caption{Nucleation temperature $T_N$, transition strength $\alpha_N$ and enthalpy ratio $\Psi_N$ (top to bottom) for BP1 (left) and BP2 (right). Line conventions are as in Fig.~\ref{fig:VI_discontinuities}.}
 \label{fig:VI_nucleation}
\end{figure}

\begin{figure}[!htbp]
 \centering
 \includegraphics[width=0.9\textwidth]{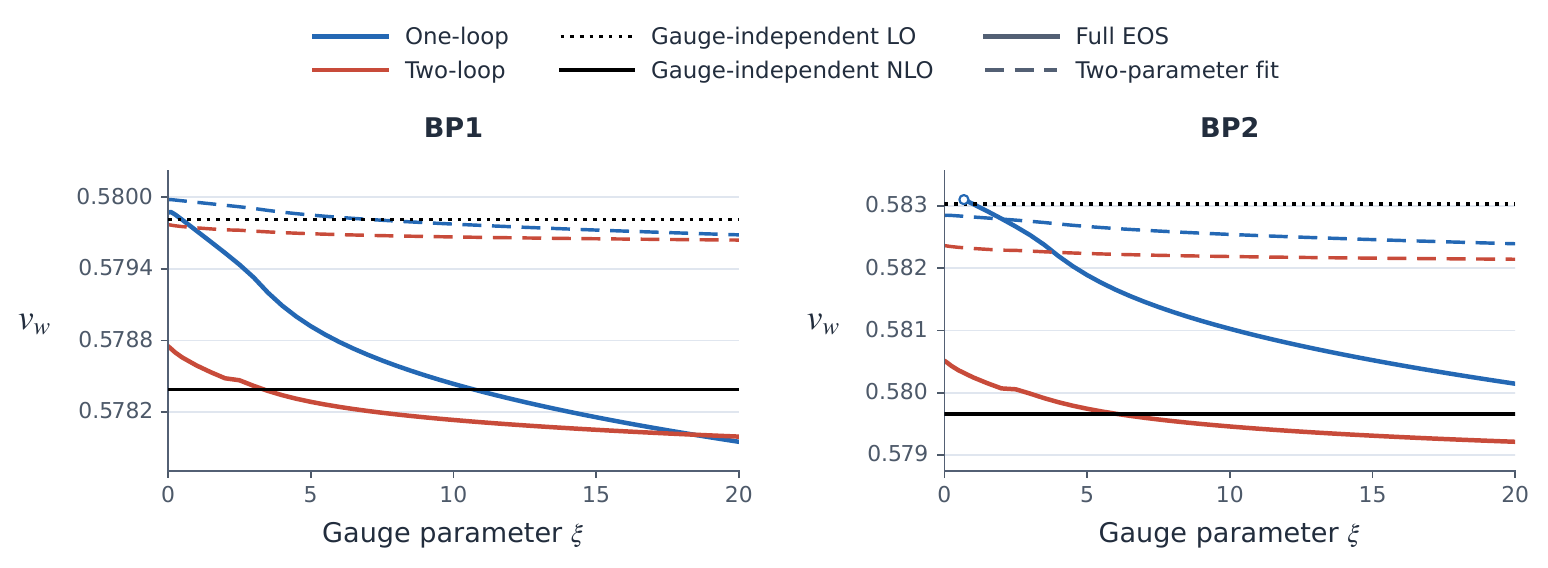}
 \caption{Stationary LTE wall velocity for BP1 (left) and BP2 (right). The black lines show the full-EOS velocities obtained with the 3d EFT inputs. The colored solid and dashed curves show the conventional full-EOS velocities and the two-parameter fit, respectively. The open blue circle marks the $\xi$ value under which there is no stable one-loop solution for BP2.}
 \label{fig:VI_wall_velocity}
\end{figure}

We use the same benchmarks, four-dimensional renormalization scale and radiation content as in Sec.~\ref{sec:bw_dep}, Table~\ref{tab:IV_parameters}.
Figures~\ref{fig:VI_discontinuities}--\ref{fig:VI_wall_velocity} overlay the thermal EFT results on the conventional curves. 
The black dotted and solid lines show the gauge-independent LO and NLO results of the 3d EFT, respectively. 
They are horizontal because the phase free energies and the nucleation exponent used to construct them are independent of the gauge-fixing parameter through the calculated order. 
The horizontal axis shows the gauge parameter $\xi$ of the conventional calculation, whose one-loop and two-loop prescriptions are defined in Sec.~\ref{sec:model}.
Table~\ref{tab:VI_gi_values} lists the 3d EFT gauge-independent predictions for both benchmarks.

\begin{table}[!htbp]
 \centering
 \begin{tabular}{lccccc}
  \toprule
  Benchmark & Order & $T_N\,[\mathrm{GeV}]$
            & $10^4\alpha_N$ & $\Psi_N$ & $v_w$ \\
  \midrule
  BP1 & LO  & 544.775 & 0.1293 & 0.999962 & 0.57981 \\
  BP1 & NLO & 545.481 & 0.1063 & 0.999968 & 0.57839 \\
  BP2 & LO  & 23.7590 & 0.6238 & 0.999818 & 0.58303 \\
  BP2 & NLO & 23.8323 & 0.5067 & 0.999851 & 0.57966 \\
  \bottomrule
 \end{tabular}
 \caption{Nucleation temperature, transition strength, enthalpy ratio and stationary LTE wall velocity obtained with the 3d EFT gauge-independent inputs. The wall velocity is computed with the full EOS.}
 \label{tab:VI_gi_values}
\end{table}

Figure~\ref{fig:VI_discontinuities} shows that all three relative discontinuities decrease from LO to NLO for both benchmarks. 
The pressure discontinuity decreases by $44\%$ for BP1 and $46\%$ for BP2, while the energy and enthalpy discontinuities decrease by about $18\%$ for both.

In Fig.~\ref{fig:VI_nucleation}, the NLO shift in $T_N$ is small ($+0.13\%$ for BP1 and $+0.31\%$ for BP2), while $\alpha_N$ decreases by $18\%$ and $19\%$, respectively. 
The enthalpy ratio $\Psi_N$ moves closer to unity in both cases. 
For each observable in Figs.~\ref{fig:VI_discontinuities} and~\ref{fig:VI_nucleation}, the 3d EFT predictions at LO and NLO lie within the ranges spanned by the conventional one-loop and two-loop curves, respectively.

Figure~\ref{fig:VI_wall_velocity} compares the resulting wall velocities.
The 3d EFT inputs yield a stable hybrid wall at both orders for each benchmark. From LO to NLO, $v_w$ decreases by $0.25\%$ for BP1 and $0.58\%$ for BP2. 
The distinction is clearest for BP2 in Landau gauge ($\xi=0$), where the conventional one-loop calculation yields no stable
LTE wall, while both 3d EFT orders give a stable solution.

\FloatBarrier

\section{Conclusion and discussion}
\label{sec:conclu}

We studied how the conventional one-loop and two-loop predictions for the stationary bubble-wall velocity $v_w$ depend on the gauge-fixing parameter $\xi$ in the local thermal equilibrium (LTE) approximation. 
We traced this dependence to two inputs of the hydrodynamic calculation: the phase free-energy densities, which determine the equations of state (EOS) on both sides of the wall, and the nucleation temperature $T_N$, which sets the temperature of the unperturbed plasma far ahead of the wall. 
For the benchmarks studied here, the two-loop calculation substantially reduces the dependence on $\xi$, although a residual dependence persists. 
For BP1, increasing $\xi$ from $0$ to $20$ decreases the full-EOS wall velocity by $0.33\%$ at one loop and $0.13\%$ at two loops. 
For BP2, the gauge artifact has a more consequential effect. 
The conventional one-loop calculation yields no stable stationary wall in Landau gauge ($\xi=0$), but a stable hybrid solution appears as $\xi$ increases. 
The gauge choice can therefore affect the conclusion that a stationary wall exists, even when the variation of $v_w$ along a stable branch is small.

We then showed how to obtain a gauge-independent prediction for $v_w$ within LTE. 
Using the dimensionally reduced thermal EFT, we computed the phase free energies and the nucleation exponent in a consistent expansion through NLO. 
The Nielsen identities ensure that the gauge dependence cancels when the NLO free-energy correction is evaluated at the LO phase minima and the NLO correction to the nucleation exponent is evaluated on the LO bubble profile. 
This gives gauge-independent EOS and a gauge-independent $T_N$ through the retained order. 
With these inputs, the same full-EOS hydrodynamic calculation yields stable hybrid walls for both benchmarks at both LO and NLO.
The BP2 result illustrates the phenomenological importance of this construction: a calculation performed in a single gauge can miss a stationary solution altogether. 
A gauge-independent determination of the wall velocity and its hydrodynamic branch provides a consistent input for predictions of the gravitational-wave signal from the plasma and for transport calculations in electroweak baryogenesis.

\appendix

\section{Determination of the Jouguet speed with the full equation of state}
\label{app:full_eos_jouguet}

The Jouguet speed $v_J$ is the limiting wall speed at which a sound signal emitted towards the wall from the fluid immediately behind it just keeps pace with the wall. 
For a detonation, the fluid ahead of the wall is at rest in the bubble-centre frame and remains at the nucleation temperature $T_N$. 
Hence Eq.~\eqref{eq:02_20_wall} fixes the upstream state. At the Jouguet point, the wall-frame velocities and temperatures satisfy
\begin{equation}
    \bar T_+ = T_N\, ,
    \qquad
    \bar v_+ = v_J\, ,
    \qquad
    \bar v_- = c_{s,-}(\bar T_-^{J})\, ,
    \label{eq:app_jouguet_conditions}
\end{equation}
where $\bar T_-^{J}$ denotes the temperature immediately behind the wall at the Jouguet point. 
The last equality follows by setting the sound velocity in Eq.~\eqref{eq:detonation_sound_velocity} to zero.
The two unknowns are therefore $\bar T_-^{J}$ and $v_J$. 
In particular, the sound speed entering the Jouguet condition must be evaluated at the downstream temperature, which is itself determined by the matching.

The required EOS inputs are the pressure and energy density in each phase and the sound speed in the broken phase. 
In terms of the phase free-energy densities introduced in Eq.~\eqref{eq:thermo_quant}, they are
\begin{equation}
    p_\pm(T) = -\mathcal F_\pm(T)\ ,
    \qquad
    e_\pm(T) = \mathcal F_\pm(T)-T\mathcal F_\pm'(T)\ ,
    \qquad
    c_{s,-}^2(T)
    = \frac{dp_-/dT}{de_-/dT}
    = \frac{\mathcal F_-'(T)}{T\mathcal F_-''(T)}\,  .
    \label{eq:app_jouguet_eos}
\end{equation}
The primes denote total temperature derivatives along the corresponding phase branch. 
The upstream quantities $p_+(T_N)$ and $e_+(T_N)$ are fixed. 
The downstream quantities $p_-(T)$, $e_-(T)$, and $c_{s,-}(T)$ are evaluated on the broken-phase branch as the trial downstream temperature $T$ is varied.

To determine this temperature, consider the two energy-momentum matching relations in Eq.~\eqref{eq:02_13}. 
The first gives the product $\bar v_+\bar v_-$ and the second gives the ratio $\bar v_+/\bar v_-$. Dividing the first by the second eliminates the upstream velocity and gives
\begin{equation}
    \bar v_-^2
    = \frac{\bar v_+\bar v_-}{\bar v_+/\bar v_-}
    = \frac{\bar p_- - \bar p_+}{\bar e_- - \bar e_+}
      \frac{\bar e_+ + \bar p_-}{\bar e_- + \bar p_+}\, .
    \label{eq:app_jouguet_vminus}
\end{equation}
Thus, for each trial $T$, the matching conditions predict the downstream flow speed. 
The Jouguet temperature is the value at which this speed equals the local sound speed. 
Explicitly, $\bar T_-^{J}$ is the solution of
\begin{equation}
    \frac{p_-(T)-p_+(T_N)}{e_-(T)-e_+(T_N)}
    \frac{e_+(T_N)+p_-(T)}{e_-(T)+p_+(T_N)}
    - c_{s,-}^2(T) = 0\, ,
    \qquad {\rm with} \quad T=\bar T_-^{J}\, .
    \label{eq:app_jouguet_temperature}
\end{equation}
This is a one-dimensional root search problem.  

Once $\bar T_-^{J}$ is known, the velocity-ratio relation in Eq.~\eqref{eq:02_13} gives the Jouguet speed directly,
\begin{equation}
    v_J
    = c_{s,-}(\bar T_-^{J})\,
      \frac{e_-(\bar T_-^{J})+p_+(T_N)}
           {e_+(T_N)+p_-(\bar T_-^{J})}.
    \label{eq:app_jouguet_speed}
\end{equation}
The root relevant to the detonation branch discussed in the main text has $c_{s,+}(T_N)<v_J<1$ and $c_{s,-}(\bar T_-^{J})<v_J$.

\section*{Acknowledgements}
This work was supported by the National Natural Science Foundation of China (NSFC) under Grants No.~12105118 and No.~11947118.
This work was supported by the Guangdong Provincial Key Laboratory Project (No.
2026B1212020007).
OpenAI ChatGPT was used to assist with coding and numerical calculations under the authors’ supervision.

\vspace{0.5cm}
\bibliographystyle{apsrev4-1}
\bibliography{refs}

@article{LIGOScientific:2016aoc,
  author = {Abbott, B. P. and others},
  collaboration = {LIGO Scientific and Virgo},
  title = {Observation of Gravitational Waves from a Binary Black Hole Merger},
  journal = {Phys. Rev. Lett.},
  volume = {116},
  year = {2016},
  pages = {061102},
  eprint = {1602.03837},
  archivePrefix = {arXiv},
  primaryClass = {gr-qc}
}

@article{NANOGrav:2023gor,
  author = {Agazie, Gabriella and others},
  collaboration = {NANOGrav},
  title = {The NANOGrav 15 yr Data Set: Evidence for a Gravitational-wave Background},
  journal = {Astrophys. J. Lett.},
  volume = {951},
  year = {2023},
  pages = {L8},
  eprint = {2306.16213},
  archivePrefix = {arXiv},
  primaryClass = {astro-ph.HE}
}

@article{Witten:1984rs,
  author = {Witten, Edward},
  title = {Cosmic Separation of Phases},
  journal = {Phys. Rev. D},
  volume = {30},
  year = {1984},
  pages = {272--285}
}

@article{Caprini:2019egz,
  author = {Caprini, Chiara and others},
  title = {Detecting gravitational waves from cosmological phase transitions with {LISA}: an update},
  journal = {JCAP},
  volume = {03},
  year = {2020},
  pages = {024},
  eprint = {1910.13125},
  archivePrefix = {arXiv},
  primaryClass = {astro-ph.CO}
}

@article{Kamionkowski:1993fg,
  author = {Kamionkowski, Marc and Kosowsky, Arthur and Turner, Michael S.},
  title = {Gravitational radiation from first order phase transitions},
  journal = {Phys. Rev. D},
  volume = {49},
  year = {1994},
  pages = {2837--2851},
  eprint = {astro-ph/9310044},
  archivePrefix = {arXiv},
  primaryClass = {astro-ph}
}

@article{Weir:2017wfa,
  author = {Weir, David J.},
  title = {Gravitational waves from a first order electroweak phase transition: a brief review},
  journal = {Phil. Trans. Roy. Soc. Lond. A},
  volume = {376},
  year = {2018},
  pages = {20170126},
  eprint = {1705.01783},
  archivePrefix = {arXiv},
  primaryClass = {hep-ph}
}

@article{Apreda:2001us,
  author = {Apreda, Riccardo and Maggiore, Michele and Nicolis, Alberto and Riotto, Antonio},
  title = {Gravitational waves from electroweak phase transitions},
  journal = {Nucl. Phys. B},
  volume = {631},
  year = {2002},
  pages = {342--368},
  eprint = {gr-qc/0107033},
  archivePrefix = {arXiv},
  primaryClass = {gr-qc}
}

@article{Morrissey:2012db,
  author = {Morrissey, David E. and Ramsey-Musolf, Michael J.},
  title = {Electroweak baryogenesis},
  journal = {New J. Phys.},
  volume = {14},
  year = {2012},
  pages = {125003},
  eprint = {1206.2942},
  archivePrefix = {arXiv},
  primaryClass = {hep-ph}
}

@article{Huang:2018aja,
  author = {Huang, Fa Peng and Qian, Zhuoni and Zhang, Mengchao},
  title = {Exploring dynamical {CP} violation induced baryogenesis by gravitational waves and colliders},
  journal = {Phys. Rev. D},
  volume = {98},
  year = {2018},
  pages = {015014},
  eprint = {1804.06813},
  archivePrefix = {arXiv},
  primaryClass = {hep-ph}
}

@article{Asadi:2021yml,
  author = {Asadi, Pouya and Kramer, Eric David and Kuflik, Eric and Ridgway, Gregory W. and Slatyer, Tracy R. and Smirnov, Juri},
  title = {Accidentally Asymmetric Dark Matter},
  journal = {Phys. Rev. Lett.},
  volume = {127},
  year = {2021},
  pages = {211101},
  eprint = {2103.09822},
  archivePrefix = {arXiv},
  primaryClass = {hep-ph}
}

@article{Azatov:2021ifm,
  author = {Azatov, Aleksandr and Vanvlasselaer, Miguel and Yin, Wen},
  title = {Dark Matter production from relativistic bubble walls},
  journal = {JHEP},
  volume = {03},
  year = {2021},
  pages = {288},
  eprint = {2101.05721},
  archivePrefix = {arXiv},
  primaryClass = {hep-ph}
}

@article{Espinosa:2010hh,
  author = {Espinosa, Jose R. and Konstandin, Thomas and No, Jose M. and Servant, Geraldine},
  title = {Energy Budget of Cosmological First-order Phase Transitions},
  journal = {JCAP},
  volume = {06},
  year = {2010},
  pages = {028},
  eprint = {1004.4187},
  archivePrefix = {arXiv},
  primaryClass = {hep-ph}
}

@article{Dorsch:2021ubz,
  author = {Dorsch, Glauber C. and Huber, Stephan J. and Konstandin, Thomas},
  title = {On the wall velocity dependence of electroweak baryogenesis},
  journal = {JCAP},
  volume = {08},
  year = {2021},
  pages = {020},
  eprint = {2106.06547},
  archivePrefix = {arXiv},
  primaryClass = {hep-ph}
}

@article{Moore:1995ua,
  author = {Moore, Guy D. and Prokopec, Tomislav},
  title = {Bubble wall velocity in a first order electroweak phase transition},
  journal = {Phys. Rev. Lett.},
  volume = {75},
  year = {1995},
  pages = {777--780},
  eprint = {hep-ph/9503296},
  archivePrefix = {arXiv},
  primaryClass = {hep-ph}
}

@article{Moore:1995si,
  author = {Moore, Guy D. and Prokopec, Tomislav},
  title = {How fast can the wall move? A study of the electroweak phase transition dynamics},
  journal = {Phys. Rev. D},
  volume = {52},
  year = {1995},
  pages = {7182--7204},
  eprint = {hep-ph/9506475},
  archivePrefix = {arXiv},
  primaryClass = {hep-ph}
}

@article{Laurent:2022jrs,
  author = {Laurent, Benoit and Cline, James M.},
  title = {First principles determination of bubble wall velocity},
  journal = {Phys. Rev. D},
  volume = {106},
  year = {2022},
  pages = {023501},
  eprint = {2204.13120},
  archivePrefix = {arXiv},
  primaryClass = {hep-ph}
}

@article{Ekstedt:2024fyq,
  author = {Ekstedt, Andreas and Gould, Oliver and Hirvonen, Joonas and Laurent, Benoit and Niemi, Lauri and Schicho, Philipp and van de Vis, Jorinde},
  title = {How fast does the WallGo? A package for computing wall velocities in first-order phase transitions},
  journal = {arXiv e-prints},
  year = {2024},
  eprint = {2411.04970},
  archivePrefix = {arXiv},
  primaryClass = {hep-ph}
}

@article{Balaji:2020yrx,
  author = {Balaji, Shyam and Spannowsky, Michael and Tamarit, Carlos},
  title = {Cosmological bubble friction in local equilibrium},
  journal = {JCAP},
  volume = {03},
  year = {2021},
  pages = {051},
  eprint = {2010.08013},
  archivePrefix = {arXiv},
  primaryClass = {hep-ph}
}

@article{BarrosoMancha:2020fay,
  author = {Barroso Mancha, Marc and Prokopec, Tomislav and Swiezewska, Bogumila},
  title = {Field-theoretic derivation of bubble-wall force},
  journal = {JHEP},
  volume = {01},
  year = {2021},
  pages = {070},
  eprint = {2005.10875},
  archivePrefix = {arXiv},
  primaryClass = {hep-th}
}

@article{Ai:2021kak,
  author = {Ai, Wen-Yuan and Garbrecht, Bjorn and Tamarit, Carlos},
  title = {Bubble wall velocities in local equilibrium},
  journal = {JCAP},
  volume = {03},
  year = {2022},
  pages = {015},
  eprint = {2109.13710},
  archivePrefix = {arXiv},
  primaryClass = {hep-ph}
}

@article{Wang:2022txy,
  author = {Wang, Shao-Jiang and Yuwen, Zi-Yan},
  title = {Hydrodynamic backreaction force of cosmological bubble expansion},
  journal = {Phys. Rev. D},
  volume = {107},
  year = {2023},
  pages = {023501},
  eprint = {2205.02492},
  archivePrefix = {arXiv},
  primaryClass = {hep-ph}
}

@article{Ai:2023see,
  author = {Ai, Wen-Yuan and Laurent, Benoit and van de Vis, Jorinde},
  title = {Model-independent bubble wall velocities in local thermal equilibrium},
  journal = {JCAP},
  volume = {07},
  year = {2023},
  pages = {002},
  eprint = {2303.10171},
  archivePrefix = {arXiv},
  primaryClass = {astro-ph.CO}
}

@article{Krajewski:2024lbo,
  author = {Krajewski, Tomasz and Lewicki, Marek and Zych, Mateusz},
  title = {Bubble-wall velocity in local thermal equilibrium: hydrodynamical simulations vs analytical treatment},
  journal = {JHEP},
  volume = {05},
  year = {2024},
  pages = {011},
  doi = {10.1007/JHEP05(2024)011},
  eprint = {2402.15408},
  archivePrefix = {arXiv},
  primaryClass = {astro-ph.CO}
}

@article{Si:2025pik,
  author = {Si, Zongguo and Wang, Hongxin and Wang, Lei and Xiao, Yang and Zhang, Yang},
  title = {The Bubble Wall Velocity in Local Thermal Equilibrium and Energy Budget with Full Effective Potential},
  journal = {arXiv e-prints},
  year = {2025},
  eprint = {2505.19584},
  archivePrefix = {arXiv},
  primaryClass = {hep-ph}
}

@article{Jackiw:1974cv,
  author = {Jackiw, R.},
  title = {Functional evaluation of the effective potential},
  journal = {Phys. Rev. D},
  volume = {9},
  year = {1974},
  pages = {1686}
}

@article{Fukuda:1975di,
  author = {Fukuda, Reijiro and Kugo, Taichiro},
  title = {Gauge Invariance in the Effective Action and Potential},
  journal = {Phys. Rev. D},
  volume = {13},
  year = {1976},
  pages = {3469}
}

@article{Nielsen:1975fs,
  author = {Nielsen, N. K.},
  title = {On the Gauge Dependence of Spontaneous Symmetry Breaking in Gauge Theories},
  journal = {Nucl. Phys. B},
  volume = {101},
  year = {1975},
  pages = {173--188}
}

@article{Patel:2011th,
  author = {Patel, Hiren H. and Ramsey-Musolf, Michael J.},
  title = {Baryon Washout, Electroweak Phase Transition, and Perturbation Theory},
  journal = {JHEP},
  volume = {07},
  year = {2011},
  pages = {029},
  eprint = {1101.4665},
  archivePrefix = {arXiv},
  primaryClass = {hep-ph}
}

@article{Andreassen:2014eha,
  author = {Andreassen, Anders and Frost, William and Schwartz, Matthew D.},
  title = {Consistent Use of Effective Potentials},
  journal = {Phys. Rev. D},
  volume = {91},
  year = {2015},
  pages = {016009},
  eprint = {1408.0287},
  archivePrefix = {arXiv},
  primaryClass = {hep-ph}
}

@article{Andreassen:2014gha,
  author = {Andreassen, Anders and Frost, William and Schwartz, Matthew D.},
  title = {Consistent Use of the Standard Model Effective Potential},
  journal = {Phys. Rev. Lett.},
  volume = {113},
  year = {2014},
  pages = {241801},
  eprint = {1408.0292},
  archivePrefix = {arXiv},
  primaryClass = {hep-ph}
}

@article{Metaxas:1995ab,
  author = {Metaxas, Dimitrios and Weinberg, Erick J.},
  title = {Gauge independence of the bubble nucleation rate in theories with radiative symmetry breaking},
  journal = {Phys. Rev. D},
  volume = {53},
  year = {1996},
  pages = {836--843},
  eprint = {hep-ph/9507381},
  archivePrefix = {arXiv},
  primaryClass = {hep-ph}
}

@article{Chiang:2017zbz,
  author = {Chiang, Cheng-Wei and Senaha, Eibun},
  title = {On gauge dependence of gravitational waves from a first-order phase transition in classical scale-invariant {U(1)'} models},
  journal = {Phys. Lett. B},
  volume = {774},
  year = {2017},
  pages = {489--493},
  eprint = {1707.06765},
  archivePrefix = {arXiv},
  primaryClass = {hep-ph}
}

@article{Gould:2021oba,
  author = {Gould, Oliver and Tenkanen, Tuomas V. I.},
  title = {On the perturbative expansion at high temperature and implications for cosmological phase transitions},
  journal = {JHEP},
  volume = {06},
  year = {2021},
  pages = {069},
  eprint = {2104.04399},
  archivePrefix = {arXiv},
  primaryClass = {hep-ph}
}

@article{Croon:2020cgk,
  author = {Croon, Djuna and Gould, Oliver and Schicho, Philipp and Tenkanen, Tuomas V. I. and White, Graham},
  title = {Theoretical uncertainties for cosmological first-order phase transitions},
  journal = {JHEP},
  volume = {04},
  year = {2021},
  pages = {055},
  eprint = {2009.10080},
  archivePrefix = {arXiv},
  primaryClass = {hep-ph}
}

@article{Lofgren:2021ogg,
  author = {Lofgren, Johan and Ramsey-Musolf, Michael J. and Schicho, Philipp and Tenkanen, Tuomas V. I.},
  title = {Nucleation at finite temperature: A gauge-invariant perturbative framework},
  journal = {Phys. Rev. Lett.},
  volume = {130},
  year = {2023},
  pages = {251801},
  eprint = {2112.05472},
  archivePrefix = {arXiv},
  primaryClass = {hep-ph}
}

@article{Hirvonen:2021zej,
  author = {Hirvonen, Joonas and Lofgren, Johan and Ramsey-Musolf, Michael J. and Schicho, Philipp and Tenkanen, Tuomas V. I.},
  title = {Computing the gauge-invariant bubble nucleation rate in finite temperature effective field theory},
  journal = {JHEP},
  volume = {07},
  year = {2022},
  pages = {135},
  eprint = {2112.08912},
  archivePrefix = {arXiv},
  primaryClass = {hep-ph}
}

@article{Hindmarsh:2020hop,
  author = {Hindmarsh, Mark B. and Luben, Marvin and Lumma, Johannes and Pauly, Martin},
  title = {Phase transitions in the early universe},
  journal = {SciPost Phys. Lect. Notes},
  volume = {24},
  year = {2021},
  pages = {1},
  eprint = {2008.09136},
  archivePrefix = {arXiv},
  primaryClass = {astro-ph.CO}
}

@article{Hindmarsh:2013xza,
  author = {Hindmarsh, Mark and Huber, Stephan J. and Rummukainen, Kari and Weir, David J.},
  title = {Gravitational waves from the sound of a first order phase transition},
  journal = {Phys. Rev. Lett.},
  volume = {112},
  year = {2014},
  pages = {041301},
  eprint = {1304.2433},
  archivePrefix = {arXiv},
  primaryClass = {hep-ph}
}

@article{Hindmarsh:2015qta,
  author = {Hindmarsh, Mark and Huber, Stephan J. and Rummukainen, Kari and Weir, David J.},
  title = {Numerical simulations of acoustically generated gravitational waves at a first order phase transition},
  journal = {Phys. Rev. D},
  volume = {92},
  number = {12},
  pages = {123009},
  year = {2015},
  doi = {10.1103/PhysRevD.92.123009},
  eprint = {1504.03291},
  archivePrefix = {arXiv},
  primaryClass = {astro-ph.CO}
}

@article{Caprini:2015zlo,
  author = {Caprini, Chiara and Hindmarsh, Mark and Huber, Stephan and Konstandin, Thomas and Kozaczuk, Jonathan and Nardini, Germano and No, Jose Miguel and Petiteau, Antoine and Schwaller, Pedro and Servant, Geraldine and others},
  title = {Science with the space-based interferometer eLISA. II: Gravitational waves from cosmological phase transitions},
  journal = {JCAP},
  volume = {04},
  year = {2016},
  pages = {001},
  eprint = {1512.06239},
  archivePrefix = {arXiv},
  primaryClass = {astro-ph.CO}
}

@article{Konstandin:2014zta,
  author = {Konstandin, Thomas and Nardini, Germano and Rues, Ingo},
  title = {From Boltzmann equations to steady wall velocities},
  journal = {JCAP},
  volume = {09},
  year = {2014},
  pages = {028},
  eprint = {1407.3132},
  archivePrefix = {arXiv},
  primaryClass = {hep-ph}
}

@article{vanDeVis:2025zvs,
  author = {van de Vis, Jorinde and Schicho, Philipp and Niemi, Lauri and Laurent, Benoit and Hirvonen, Joonas and Gould, Oliver},
  title = {WallGo investigates: Theoretical uncertainties in the bubble wall velocity},
  journal = {JHEP},
  volume = {04},
  year = {2026},
  pages = {041},
  eprint = {2510.27691},
  archivePrefix = {arXiv},
  primaryClass = {hep-ph}
}

@article{Branchina:2026gqf,
  author = {Branchina, Carlo and Conaci, Angela and Delle Rose, Luigi and De Curtis, Stefania},
  title = {Bubble wall velocity with out-of-equilibrium corrections},
  journal = {Phys. Rev. D},
  volume = {113},
  number = {3},
  pages = {035024},
  year = {2026},
  doi = {10.1103/nmkw-7kgk},
  eprint = {2510.21942},
  archivePrefix = {arXiv},
  primaryClass = {hep-ph}
}

@article{Coleman:1977py,
  author = {Coleman, Sidney},
  title = {The Fate of the False Vacuum. 1. Semiclassical Theory},
  journal = {Phys. Rev. D},
  volume = {15},
  year = {1977},
  pages = {2929--2936},
  note = {[Erratum: Phys. Rev. D 16, 1248 (1977)]}
}

@article{Callan:1977pt,
  author = {Callan, Curtis G. and Coleman, Sidney},
  title = {The Fate of the False Vacuum. 2. First Quantum Corrections},
  journal = {Phys. Rev. D},
  volume = {16},
  year = {1977},
  pages = {1762--1768}
}

@article{Linde:1980tt,
  author = {Linde, Andrei D.},
  title = {Fate of the False Vacuum at Finite Temperature: Theory and Applications},
  journal = {Phys. Lett. B},
  volume = {100},
  year = {1981},
  pages = {37--40}
}

@article{RamseyMusolf:2024LTE,
  author = {Ramsey-Musolf, Michael J. and Tenkanen, Tuomas V. I. and Tran, Van Que},
  title = {Refining gravitational wave and collider physics dialogue via singlet scalar extension},
  journal = {JHEP},
  volume = {09},
  pages = {260},
  year = {2026},
  doi = {10.1007/JHEP09(2026)260},
  eprint = {2409.17554},
  archivePrefix = {arXiv},
  primaryClass = {hep-ph}
}

@article{Gould:2024LTE,
  author = {Gould, Oliver and Saffin, Paul M.},
  title = {Perturbative gravitational wave predictions for the real-scalar extended Standard Model},
  journal = {JHEP},
  volume = {03},
  pages = {105},
  year = {2025},
  doi = {10.1007/JHEP03(2025)105},
  eprint = {2411.08951},
  archivePrefix = {arXiv},
  primaryClass = {hep-ph}
}

@article{Feng:2026Gauge,
  author = {Feng, Wan-Zhe and Zhang, Zi-Hui},
  title = {Gauge-independent gravitational waves from a minimal dark {$U(1)$} sector with viable dark matter candidates},
  journal = {arXiv e-prints},
  year = {2026},
  eprint = {2602.14866},
  archivePrefix = {arXiv},
  primaryClass = {hep-ph}
}

@article{Athron:2022Supercool,
  author = {Athron, Peter and Bal{\'a}zs, Csaba and Morris, Lachlan},
  title = {Supercool subtleties of cosmological phase transitions},
  journal = {JCAP},
  volume = {03},
  pages = {006},
  year = {2023},
  doi = {10.1088/1475-7516/2023/03/006},
  eprint = {2212.07559},
  archivePrefix = {arXiv},
  primaryClass = {hep-ph}
}

@article{Athron:2023Review,
  author = {Athron, Peter and Bal{\'a}zs, Csaba and Fowlie, Andrew and Morris, Lachlan and Wu, Lei},
  title = {Cosmological phase transitions: from perturbative particle physics to gravitational waves},
  journal = {Prog. Part. Nucl. Phys.},
  volume = {135},
  pages = {104094},
  year = {2024},
  doi = {10.1016/j.ppnp.2023.104094},
  eprint = {2305.02357},
  archivePrefix = {arXiv},
  primaryClass = {hep-ph}
}

@article{Megevand:2013stability,
  author = {M{\'e}gevand, Ariel and Membiela, Federico Agust{\'i}n},
  title = {Stability of cosmological deflagration fronts},
  journal = {Phys. Rev. D},
  volume = {89},
  year = {2014},
  pages = {103507},
  doi = {10.1103/PhysRevD.89.103507},
  eprint = {1311.2453},
  archivePrefix = {arXiv},
  primaryClass = {astro-ph.CO}
}

@article{Arnold:1992rz,
  author = {Arnold, Peter B. and Espinosa, Olivier},
  title = {The Effective Potential and First-Order Phase Transitions: Beyond Leading Order},
  journal = {Phys. Rev. D},
  volume = {47},
  pages = {3546--3579},
  year = {1993},
  doi = {10.1103/PhysRevD.47.3546},
  eprint = {hep-ph/9212235},
  archivePrefix = {arXiv},
  primaryClass = {hep-ph},
  note = {Erratum: Phys. Rev. D 50, 6662 (1994)}
}

@article{Funakubo:2012two,
  author = {Funakubo, Koichi and Senaha, Eibun},
  title = {Two-loop effective potential, thermal resummation and first-order phase transitions: Beyond the high-temperature expansion},
  journal = {Phys. Rev. D},
  volume = {87},
  pages = {054003},
  year = {2013},
  doi = {10.1103/PhysRevD.87.054003},
  eprint = {1210.1737},
  archivePrefix = {arXiv},
  primaryClass = {hep-ph}
}

@article{Martin:2018gauge,
  author = {Martin, Stephen P. and Patel, Hiren H.},
  title = {Two-loop effective potential for generalized gauge fixing},
  journal = {Phys. Rev. D},
  volume = {98},
  pages = {076008},
  year = {2018},
  doi = {10.1103/PhysRevD.98.076008},
  eprint = {1808.07615},
  archivePrefix = {arXiv},
  primaryClass = {hep-ph}
}

@article{Wainwright:2011kj,
  author = {Wainwright, Carroll L.},
  title = {{CosmoTransitions}: Computing cosmological phase transition temperatures and bubble profiles with multiple fields},
  journal = {Comput. Phys. Commun.},
  volume = {183},
  pages = {2006--2013},
  year = {2012},
  doi = {10.1016/j.cpc.2012.04.004},
  eprint = {1109.4189},
  archivePrefix = {arXiv},
  primaryClass = {hep-ph}
}

@article{Ertas:2021HotDarkSectors,
  author        = {Ertas, Fatih and Kahlhoefer, Felix and Tasillo, Carlo},
  title         = {Turn up the volume: Listening to phase transitions in hot dark sectors},
  journal       = {JCAP},
  volume        = {02},
  pages         = {014},
  year          = {2022},
  doi           = {10.1088/1475-7516/2022/02/014},
  eprint        = {2109.06208},
  archivePrefix = {arXiv},
  primaryClass  = {astro-ph.CO}
}

@article{Andersen:1997scalarPressure,
  author = {Andersen, Jens O.},
  title = {The Free Energy in Scalar Electrodynamics at High Temperature},
  journal = {arXiv e-prints},
  year = {1997},
  url = {https://arxiv.org/abs/hep-ph/9709294},
  eprint = {hep-ph/9709294},
  archivePrefix = {arXiv}
}

@article{Liu:2025GaugeNucleation,
  author = {Liu, Jie and Qin, Renhui and Bian, Ligong},
  title = {Gauge-invariant bubble nucleation and gravitational waves from
           first-order electroweak phase transitions},
  journal = {Phys. Rev. D},
  volume = {114},
  pages = {L031703},
  year = {2026},
  doi = {10.1103/45ks-x47h},
  eprint = {2512.05565},
  archivePrefix = {arXiv},
  primaryClass = {hep-ph}
}

@article{Wang:2020BeyondLeadingLog,
  author = {Wang, Xiao and Huang, Fa Peng and Zhang, Xinmin},
  title = {Bubble wall velocity beyond leading-log approximation in electroweak phase transition},
  journal = {arXiv e-prints},
  year = {2020},
  eprint = {2011.12903},
  archivePrefix = {arXiv},
  primaryClass = {hep-ph}
}

@article{Jiang:2023InertWall,
  author = {Jiang, Siyu and Huang, Fa Peng and Wang, Xiao},
  title = {Bubble wall velocity during electroweak phase transition in the inert doublet model},
  journal = {Phys. Rev. D},
  volume = {107},
  pages = {095005},
  year = {2023},
  doi = {10.1103/PhysRevD.107.095005},
  eprint = {2211.13142},
  archivePrefix = {arXiv},
  primaryClass = {hep-ph}
}

@article{Wang:2021BeyondBag,
  author = {Wang, Xiao and Huang, Fa Peng and Zhang, Xinmin},
  title = {Energy budget and the gravitational wave spectra beyond the bag model},
  journal = {Phys. Rev. D},
  volume = {103},
  pages = {103520},
  year = {2021},
  doi = {10.1103/PhysRevD.103.103520},
  eprint = {2010.13770},
  archivePrefix = {arXiv},
  primaryClass = {astro-ph.CO}
}

@article{Wang:2023ModelDependent,
  author = {Wang, Xiao and Tian, Chi and Huang, Fa Peng},
  title = {Model-dependent analysis method for energy budget of the cosmological first-order phase transition},
  journal = {JCAP},
  volume = {07},
  pages = {006},
  year = {2023},
  doi = {10.1088/1475-7516/2023/07/006},
  eprint = {2301.12328},
  archivePrefix = {arXiv},
  primaryClass = {hep-ph}
}

@article{Wang:2020Supercooled,
  author = {Wang, Xiao and Huang, Fa Peng and Zhang, Xinmin},
  title = {Phase transition dynamics and gravitational wave spectra of strong first-order phase transition in supercooled universe},
  journal = {JCAP},
  volume = {05},
  pages = {045},
  year = {2020},
  doi = {10.1088/1475-7516/2020/05/045},
  eprint = {2003.08892},
  archivePrefix = {arXiv},
  primaryClass = {hep-ph}
}

@article{Tang:2026CxSMWall,
  author = {Tang, Shihang and Huang, Fa Peng and Idegawa, Chikako},
  title = {Precise bubble wall velocity in a specific phase transition pattern in the {CxSM} and beyond},
  journal = {arXiv e-prints},
  year = {2026},
  eprint = {2609.11747},
  archivePrefix = {arXiv},
  primaryClass = {hep-ph}
}

@article{Jiang:2023FilteredDM,
  author = {Jiang, Siyu and Huang, Fa Peng and Li, Chong Sheng},
  title = {Hydrodynamic effects on the filtered dark matter produced by a first-order phase transition},
  journal = {Phys. Rev. D},
  volume = {108},
  pages = {063508},
  year = {2023},
  doi = {10.1103/PhysRevD.108.063508},
  eprint = {2305.02218},
  archivePrefix = {arXiv},
  primaryClass = {hep-ph}
}

@article{Qiu:2026WallBraking,
  author = {Qiu, Dayun and Jiang, Siyu and Huang, Fa Peng},
  title = {A new source of phase transition gravitational waves: heavy particle braking across bubble walls},
  journal = {JHEP},
  volume = {02},
  pages = {112},
  year = {2026},
  doi = {10.1007/JHEP02(2026)112},
  eprint = {2508.04314},
  archivePrefix = {arXiv},
  primaryClass = {hep-ph}
}

@article{Athron:2022GaugeUncertainties,
  author = {Athron, Peter and Bal{\'a}zs, Csaba and Fowlie, Andrew and
            Morris, Lachlan and White, Graham and Zhang, Yang},
  title = {How arbitrary are perturbative calculations of the electroweak phase transition?},
  journal = {JHEP},
  volume = {01},
  pages = {050},
  year = {2023},
  doi = {10.1007/JHEP01(2023)050},
  eprint = {2208.01319},
  archivePrefix = {arXiv},
  primaryClass = {hep-ph}
}

@article{Zeng:2026ThermalTools,
  author = {Zeng, Xinran and Zhang, Yang},
  title = {Numerical Tools for Electroweak Phase Transition},
  journal = {Universe},
  volume = {12},
  number = {3},
  pages = {73},
  year = {2026},
  doi = {10.3390/universe12030073}
}

@article{Xiao:2023NanoHertz,
  author = {Xiao, Yang and Yang, Jin Min and Zhang, Yang},
  title = {Implications of nano-{Hertz} gravitational waves on electroweak phase
           transition in the singlet dark matter model},
  journal = {Sci. Bull.},
  volume = {68},
  pages = {3158--3164},
  year = {2023},
  doi = {10.1016/j.scib.2023.11.025},
  eprint = {2307.01072},
  archivePrefix = {arXiv},
  primaryClass = {hep-ph}
}

@article{Han:2020WallBenchmarks,
  author = {Han, Xiao-Fang and Wang, Lei and Zhang, Yang},
  title = {Dark matter, electroweak phase transition, and gravitational waves
           in the type {II} two-{Higgs}-doublet model with a singlet scalar field},
  journal = {Phys. Rev. D},
  volume = {103},
  pages = {035012},
  year = {2021},
  doi = {10.1103/PhysRevD.103.035012},
  eprint = {2010.03730},
  archivePrefix = {arXiv},
  primaryClass = {hep-ph}
}

@article{Guo:2023NucleationUncertainty,
  author = {Guo, Huai-Ke and Li, Song and Xiao, Yang and Yang, Jin Min and Zhang, Yang},
  title = {Estimating the uncertainty of cosmological first order phase transitions
           with numerical simulations of bubble nucleation},
  journal = {Phys. Rev. D},
  volume = {110},
  pages = {063541},
  year = {2024},
  doi = {10.1103/PhysRevD.110.063541},
  eprint = {2310.04654},
  archivePrefix = {arXiv},
  primaryClass = {hep-ph}
}

@article{Feng:2024HiddenHydro,
  author = {Feng, Wan-Zhe and Li, Jinzheng and Nath, Pran},
  title = {Cosmologically consistent analysis of gravitational waves from hidden sectors},
  journal = {Phys. Rev. D},
  volume = {110},
  pages = {015020},
  year = {2024},
  doi = {10.1103/PhysRevD.110.015020},
  eprint = {2403.09558},
  archivePrefix = {arXiv},
  primaryClass = {hep-ph}
}

@article{Feng:2026Cogenesis,
  author = {Feng, Wan-Zhe and Li, Jinzheng and Nath, Pran and Ye, Zong-Huan},
  title = {Gauge-independent gravitational waves from cogenesis in a {$B-L$} conserving universe},
  journal = {Phys. Rev. D},
  volume = {113},
  pages = {063504},
  year = {2026},
  doi = {10.1103/kvq2-glq5},
  eprint = {2510.13770},
  archivePrefix = {arXiv},
  primaryClass = {hep-ph}
}

@article{Feng:2026SupercoolPPO,
  author = {Feng, Wan-Zhe and Ye, Zong-Huan and Zhang, Zi-Hui},
  title = {Supercool with {PPO}: Exploring Supercooled Phase Transitions via Reinforcement Learning},
  journal = {arXiv e-prints},
  year = {2026},
  eprint = {2606.26251},
  archivePrefix = {arXiv},
  primaryClass = {hep-ph}
}

@article{Chen:2023AsymmetricDarkGW,
  author = {Chen, Zien and Ye, Kairui and Zhang, Mengchao},
  title = {Asymmetric dark matter with a spontaneously broken {$U(1)'$}: Self-interaction and gravitational waves},
  journal = {Phys. Rev. D},
  volume = {107},
  pages = {095027},
  year = {2023},
  doi = {10.1103/PhysRevD.107.095027},
  eprint = {2303.11820},
  archivePrefix = {arXiv},
  primaryClass = {hep-ph}
}

@article{Han:2024NanoHertzSIDM,
  author = {Han, Chengcheng and Xie, Ke-Pan and Yang, Jin Min and Zhang, Mengchao},
  title = {Self-interacting dark matter implied by nano-{Hertz} gravitational waves},
  journal = {Phys. Rev. D},
  volume = {109},
  pages = {115025},
  year = {2024},
  doi = {10.1103/PhysRevD.109.115025},
  eprint = {2306.16966},
  archivePrefix = {arXiv},
  primaryClass = {hep-ph}
}

@article{Li:2026SecludedDarkGW,
  author = {Li, Song and Yang, Jin Min and Zhang, Mengchao and Zhang, Yang and Zhu, Rui},
  title = {Can a secluded self-interacting dark sector generate detectable gravitational waves?},
  journal = {JHEP},
  volume = {08},
  pages = {180},
  year = {2026},
  doi = {10.1007/JHEP08(2026)180},
  eprint = {2502.04108},
  archivePrefix = {arXiv},
  primaryClass = {hep-ph}
}

@article{Li:2025DarkHiggsBounds,
  author = {Li, Song and Yang, Jin Min and Zhang, Mengchao and Zhu, Rui},
  title = {Theoretical bounds on dark {Higgs} mass in a self-interacting dark matter model with {$U(1)'$}},
  journal = {Phys. Rev. D},
  volume = {111},
  pages = {035005},
  year = {2025},
  doi = {10.1103/PhysRevD.111.035005},
  eprint = {2405.18226},
  archivePrefix = {arXiv},
  primaryClass = {hep-ph}
}

@article{Su:2021HiggsFactories,
  author = {Su, Wei and Williams, Anthony G. and Zhang, Mengchao},
  title = {Strong first order electroweak phase transition in {2HDM} confronting future {$Z$} {\&} {Higgs} factories},
  journal = {JHEP},
  volume = {04},
  pages = {219},
  year = {2021},
  doi = {10.1007/JHEP04(2021)219},
  eprint = {2011.04540},
  archivePrefix = {arXiv},
  primaryClass = {hep-ph}
}

@article{Song:2022EWPTPrecision,
  author = {Song, Huayang and Su, Wei and Zhang, Mengchao},
  title = {Electroweak phase transition in {2HDM} under {Higgs}, {$Z$}-pole, and {$W$} precision measurements},
  journal = {JHEP},
  volume = {10},
  pages = {048},
  year = {2022},
  doi = {10.1007/JHEP10(2022)048},
  eprint = {2204.05085},
  archivePrefix = {arXiv},
  primaryClass = {hep-ph}
}

@article{Wang:2019LeptonSpecific,
  author = {Wang, Lei and Yang, Jin Min and Zhang, Mengchao and Zhang, Yang},
  title = {Revisiting lepton-specific {2HDM} in light of muon {$g-2$} anomaly},
  journal = {Phys. Lett. B},
  volume = {788},
  pages = {519--529},
  year = {2019},
  doi = {10.1016/j.physletb.2018.11.045},
  eprint = {1809.05857},
  archivePrefix = {arXiv},
  primaryClass = {hep-ph}
}

@article{Li:2025DarkHiggsModel,
  author = {Li, Song and Yang, Jin Min and Zhang, Mengchao and Zhang, Yang and Zhu, Rui},
  title = {Unraveling dark Higgs mechanism via dark photon production at an {$e^{+}e^{-}$} collider},
  journal = {JHEP},
  volume = {01},
  pages = {071},
  year = {2026},
  doi = {10.1007/JHEP01(2026)071},
  eprint = {2506.20208},
  archivePrefix = {arXiv},
  primaryClass = {hep-ph}
}

\end{document}